\documentclass[
    aps,
    prd,
    reprint,
    superscriptaddress,
    nofootinbib
]{revtex4-2}

\usepackage{amsmath}
\usepackage{amssymb}
\usepackage{amsfonts}
\usepackage{mathtools}
\usepackage{bm}
\usepackage{dsfont}

\usepackage{graphicx}
\usepackage[caption=false]{subfig}

\usepackage{booktabs}
\usepackage{multirow}

\usepackage{color}
\usepackage{enumitem}

\usepackage[colorlinks=true,
            linkcolor=blue,
            citecolor=blue,
            urlcolor=blue]{hyperref}

\graphicspath{{Images/}}

\begin{document}


\title{Photon Regions and Sky Maps in Genuine Kerr--Bertotti--Robinson Spacetime}

\author{Haider Khan}
\email{mhkhan@cft.edu.pl}
\affiliation{Center for Theoretical Physics, Polish Academy of Sciences, Warsaw, Poland}



\begin{abstract}
We study gravitational lensing and finite-distance sky maps in the neutral branch, Kerr–BR$_0$, of the Kerr--Newman--Bertotti--Robinson spacetime which describes a charged rotating black hole in an external electromagnetic field. We classify the spherical photon regions outside the horizon, or outside an excised core in the horizonless case, by their radial bands and stability. Based on the structure of the photon regions, we identify four regimes of the spin parameter $a$ and discuss the photon region features by varying the magnetic field parameter $B$. We identify multiple critical values of $B$ that mark the merging, disappearance, re-appearance and stability of these photon regions including in the naked singularity regime. We then classify the past-directed null rays of a finite-distance observer into direct and reflected capture, direct and reflected arrival at a source sphere, and trapping. This classification influences the black hole shadow as we show that the critical curve need not coincide with the shadow edge.
\end{abstract}

\maketitle


\section{INTRODUCTION}
\label{sec:introduction}
Black Holes are remarkably simple solutions of the Einstein field equations. Think of the myriad of parameters needed to describe other astrophysical objects. The fundamental properties of stars include their mass, radius, luminosity, effective temperature and chemical composition (see Chapter 2 of \cite{LamersLevesque2017}). Similarly, galaxies are characterized by a multitude of physical properties, including their stellar mass, luminosity, morphology, gas content and kinematics \cite{BlantonMoustakas2009}. On the other hand, stationary and asymptotically flat electrovacuum black holes, more generally known as \textit{Kerr-Newman} black holes \cite{Newman1965}, can be completely characterized by only three independent parameters: mass $m$, spin $a$ and charge $e$ \cite{Carter1971,Chrusciel2012}.

However, astrophysical black holes are not isolated and may exist in a variety of environments containing matter, radiation and electromagnetic fields that can influence the structure of the spacetime. For example, the supermassive black hole in the center of the Milky Way, Sagittarius A*, is believed to be in the proximity of a magnetar \cite{Eatough2013,Mori2013}. There is sufficient evidence for the presence of strong magnetic fields throughout the universe \cite{Han2017}. Such fields are far too weak to curve spacetime appreciably, but exact strong-field solutions are useful laboratories for the nonlinear interaction between a black hole and an external field. Therefore, we study one such ideal framework describing a Kerr-Newman black hole in a homogeneous electromagnetic field universe described by the \textit{Bertotti-Robinson} solution. The recently constructed Kerr--Newman--Bertotti-Robinson (KN-BR) solution of the Einstein-Maxwell equations describes such a framework \cite{Ovcharenko2026}.

We study strong gravitational lensing in the neutral branch ($e=0$) of the KN-BR solution referred to as Kerr-BR$_0$. This spacetime is distinct from the specially charged Kerr-BR$_s$ solution discussed in \cite{PodolskyOvcharenko2025}. Recent studies have investigated the optical properties of KN-BR black holes, including their unstable spherical photon orbits, shadows and thin-disk images \cite{Wang2026,Wan2026,Yan2026}. Since the solution admits a Carter-like separation constant for null geodesics, the geodesic equations are fully integrable for light rays. We use this integrability condition and identify up to two photon regions outside the event horizon of the black hole spacetime and investigate their stability. The inner radially unstable photon region (oustide the horizon)
smoothly deforms from the known Kerr photon region for a non-zero $B$ while there exists an outer radially stable photon region.  These photon regions are significantly influenced by the magnetic field $B$ and the spin of the black hole $a$. Depending on these parameters, the photon regions can merge, disappear and reappear, with their radial stability also changing across the parameter space. We present multiple critical magnetic field values that highlight these transitions. We also split the spin parameter into four regimes on the basis of intersections and mergers of the critical magnetic field curves.

We also report a classification of null geodesics in the observer's sky. In addition to the geodesics that reach the black hole horizon or the sky directly, respectively contributing to the dark and bright parts of the observer's sky, we recognize light rays that encounter a radial turning point before being captured by the black hole, which we refer to as bounce-capture trajectories. Additionally, there exist rays that are radially bounded in an interval containing the observer and we classify them as trapped. Since neither the bounce capture nor the trapped regions can connect the observer to the light sources, they both appear dark in the observer's sky. We quantify the fractions of these classes as functions of source and observer placement. 

The study of black hole shadow has garnered considerable interest, particularly following the Event Horizon Telescope's first images of the supermassive black hole in M87 \cite{EHT2019}. The understanding of spherical geodesics and their projection onto the observer's sky, commonly referred to as the critical curve for the radially unstable spherical geodesics, is crucial to the study of the black hole shadow curve \cite{Grenzebach2014,PerlickTsupko2022}. While in conventional black hole spacetimes, the shadow edge is associated with the light rays that asymptotically approach the radially unstable photon orbits, the presence of bounce capture and trapped regions in the Kerr-BR$_0$ spacetime complicates this correspondence: not every arc of the critical curve separates bright and dark regions of the observer's sky. Therefore, we identify the shadow edge directly from the global classification of null geodesics, and distinguish the critical curve arcs that separate bright regions from dark regions from those that do not. Related nontrivial behaviour has also been found in magnetized black-hole spacetimes \cite{LimaJunior2021}.

This paper is organized as follows: In Sec. \ref{sec:spacetime} we review the KN-BR metric. In Sec. \ref{sec:null_geodesics} we introduce the equations of motion and present the case of radial confinement of geodesics. In Sec. \ref{sec:spherical_geodesics} we set forth the equations for spherical geodesics and solve for critical magnetic field values. In Sec. \ref{sec:morphology} we discuss the structure and stability of the spherical geodesics. In Sec. \ref{sec:full_sky_geodesic_classification} we present the classification of null geodesics by radial motion and black hole shadow formulation. We conclude in Sec. \ref{sec:conclusions}.

\section{SPACETIME}
\label{sec:spacetime}
The Kerr-Newman-Bertotti-Robinson (KN-BR) metric \cite{Ovcharenko2026} in Boyer--Lindquist (BL) coordinates has the form
\begin{align}
    ds^2 = \frac{1}{\Omega^2}\Bigg[-\frac{Q}{\rho^2}(dt-a\sin^2\theta d\varphi)^2+\frac{\rho^2}{Q}dr^2+\frac{\rho^2}{P}d\theta^2\nonumber\\
    +\frac{P}{\rho^2}\sin^2\theta(adt-(r^2+a^2)d\varphi)^2\Bigg],
\end{align}
where $(m,a,e,B)$ are the mass, spin, charge and magnetic field parameters, respectively. The metric functions are given by
\begin{subequations}
\label{eq:metric_functions}
\begin{align}
    \rho(r,\theta)^2 &= r^2+a^2\cos^2\theta,
    \label{eq:rho}\\
    P(\theta) &= 1+B^2\mu^2\cos^2\theta,
    \label{eq:P}\\
    Q(r) &= I(r)\Delta(r),
    \label{eq:Q}\\
    \Omega(r,\theta)^2 &= I(r)-B^2\Delta(r)\cos^2\theta,
    \label{eq:Omega}\\
    I(r) &= (1+kBr)^2+B^2r^2,
    \label{eq:I}\\
    \Delta(r) &= (1+k^2)a^2-2mr
    +(1+k^2-e^2/a^2)r^2.
    \label{eq:Delta}
\end{align}
\end{subequations}
    Similarly, the auxiliary constants are given by
    \begin{subequations}
\label{eq:auxilliary_functions}
\begin{align}
    k &= \frac{e\,s-amB}{a(1+e^2B^2)},
    \label{eq:k}\\
    s^2 &= 1+(e^2-a^2)B^2-(m^2+e^2)a^2B^4,
    \label{eq:s}\\
    \mu^2 &= m^2-(1+k^2)^2a^2+(1+k^2)e^2.
    \label{eq:mu}
\end{align}
\end{subequations}
The azimuth has period $\Delta\varphi=2\pi C$, with $C=1/(1+B^2\mu^2)$ \cite{Ovcharenko2026}. This removes the conical singularity on both axes at once, since $P(0)=P(\pi)$, and requires $B<B_\Omega$ (Eq. \eqref{eq:s2_condition}). We use $B<B_{\rm CTC}<B_\Omega$ (Eq. \eqref{eq:B_CTC_condition}).

The metric determinant is given by
\begin{equation}
    \det(g_{\mu\nu})=
-\frac{\rho^4\sin^2\theta}{\Omega^8}.
\end{equation}
We work in $m=1$ scaling with the rescaled parameters given in Appendix \ref{app:scaling}. After initial results, we will work with a neutral spacetime $(e=0)$ referred to as Kerr-BR$_0$ in Ref. \cite{Ovcharenko2026}.

For $a>m/(1+m^2B^2)$ one has $\mu^2<0$ and no horizon. For $e=0$ the metric and potential depend on $\mu$ only through $\mu^2$. The only curvature singularity is the ring $\rho=0$; $P>0$ for $B<B_\Omega$, so both axes and $C$ remain regular (see Sec. \ref{sec:critical_values}). 

Since the spacetime is stationary and axisymmetric, we have two constants of motion
\begin{align}
    E &= -g_{tt} \dot t - g_{t\varphi} \dot \varphi ,\\
L &= g_{t\varphi} \dot t + g_{\varphi\varphi} \dot \varphi ,
\end{align}
where the dot notation refers to differentiation with respect to an affine parameter. For null geodesics, the constants are
\begin{align}
E &= \frac{\left(Q-Pa^{2}\sin^{2}\theta\right)\dot t
      - a\sin^{2}\theta\left[Q-P\left(r^{2}+a^{2}\right)\right]\dot\varphi}
      {\Omega^{2}\rho^{2}}, \\
L &= \frac{\sin^{2}\theta}{\Omega^{2}\rho^{2}}
      \Big\{ a\left[Q-P\left(r^{2}+a^{2}\right)\right]\dot t\\\nonumber
      &+ \left[P\left(r^{2}+a^{2}\right)^{2}-a^{2}Q\sin^{2}\theta\right]\dot\varphi \Big\}.
\end{align}
The null Hamilton-Jacobi (HJ) equation is separable and produces the separation constant \cite{Carter1968} (cf. Eq. (2.9) of Ref. \cite{Wan2026})
\begin{equation}
    K\coloneqq 
    \frac{\left[(r^2+a^2)E-aL\right]^2}{Q}-Qp_r^2\coloneqq\frac{\left[a\sin^2\theta E-L\right]^2}{P\sin^2\theta}+Pp_\theta^2.
\end{equation}
In contrast to the magnetized black hole Ernst spacetime \cite{Ernst1976}, where the Hamilton–Jacobi equation is generally not separable and orbits can be chaotic \cite{Khan2025}, null geodesics here are fully integrable (Eqs. \eqref{eq:dot_t}--\eqref{eq:dot_theta}).
\section{NULL GEODESICS}
We work with null geodesics that follow
\begin{equation}
    \mathcal{L}=\frac{1}{2}g_{\mu\nu}\dot x^\mu\dot x^\nu=0.
\end{equation}
\label{sec:null_geodesics}
\subsection{Equations of motion}
Using $p_\theta=g_{\theta\theta}\dot\theta$ and $p_r=g_{rr}\dot r$, Ref. \cite{Wan2026}  showed that we get the equations of motion for the four coordinates
\begin{align}
    \frac{\rho^2}{\Omega^2}\dot t &= \frac{ [P(r^2+a^2)^2 - a^2Q\sin^2\theta]E + a[Q-P(r^2+a^2)]L}{QP}, \label{eq:dot_t}\\
    \frac{\rho^2}{\Omega^2}\dot\varphi &= -\frac{ a\sin^2\theta[Q-P(r^2+a^2)]E-(Q-a^2 P\sin^2\theta)L}{QP\sin^2\theta}, \label{eq:dot_phi}\\
   \frac{\rho^2}{\Omega^2} \dot r &= \pm\sqrt{[(r^2+a^2)E-aL]^2-QK}, \label{eq:dot_r}\\
    \frac{\rho^2}{\Omega^2}\dot\theta &= \pm\sqrt{PK-\frac{(a\sin^2\theta E-L)^2}{\sin^2\theta}}. \label{eq:dot_theta}
\end{align}
Thus, the geodesic equations are completely integrable for null geodesics. Since null geodesic trajectories are invariant under conformal transformations, their paths are independent of the conformal factor $\Omega$, although their affine parametrization is not.

We can define the radial and angular potentials as 
\begin{equation}
    \mathcal R(r)=\left[(r^2+a^2)E-aL\right]^2-QK,
\label{eq: R}
\end{equation}
\begin{equation}
    \Theta(\theta)=PK-
\frac{(a\sin^2\theta E-L)^2}{\sin^2\theta}.
\label{eq:Theta}
\end{equation}
The radial and angular equations then become
\begin{equation}
    \dot r^2=\frac{\Omega^4}{\rho^4}\mathcal R(r),
\qquad
\dot\theta^2=\frac{\Omega^4}{\rho^4}\Theta(\theta).
\label{eq: Potentials}
\end{equation}
\subsection{Radial Confinement}
\label{sec:radial_confinement}
 Equation \eqref{eq: Potentials} requires that $\mathcal R\ge0$. Using Eq.  \eqref{eq: R}, we get
 \begin{align*}
     \left[r^2+a^2-a\frac{L}{E}\right]^2-Q(r)\frac{K}{E^2}\ge0.
 \end{align*}
As $r\to \infty$, this expression reduces to
\begin{align}
    \frac{K}{E^2}&\le \frac{1}{B^2\left(1+k^2\right)\left(1+k^2-e^2/a^2\right)}\coloneqq \left(\frac{K}{E^2}\right)_{\mathrm{max}},
\end{align}
given that $1+k^2-e^2/a^2>0$. For $e=0$, this expression is further simplified
\begin{equation}
    \left(\frac{K}{E^2}\right)_{\mathrm{max}} = \frac{1}{B^2(1+m^2B^2)^2}.
\end{equation}
Rays with $K/E^2>(K/E^2)_{\max}$ have $\mathcal R<0$ at large $r$ and therefore turn around at a finite $r_{\max}$, whereas rays with $K/E^2<(K/E^2)_{\max}$ can reach arbitrarily large radii. However, the existence of an allowed interval extending to arbitrarily large $r$ does not by itself imply that a ray starting at a given radius can reach the outer boundary: the ray must lie on the connected outer allowed branch, with no intervening zero of the radial potential that blocks its passage.

For $K/E^2=(K/E^2)_{\max}$ the $r^4$ term of $\hat{\mathcal R}$ cancels and (for $m=1$) $\hat{\mathcal R}\simeq 4r^3/(1+B^2)>0$ (the full expression is given in Appendix \ref{app:radial_confinement}); the surface $r=\infty$ is then reached at finite affine parameter as a turning point for a ray on the connected outer branch. We do not make statements about the continuation across $r=\infty$; its extended geometry is studied in Refs. \cite{Ovcharenko2026Global,Zhou2026Extended}.
This surface is \emph{not} an asymptotic region. For $e=0$ and $0<\theta<\pi$, in terms of $u=1/r$ one finds as $u\to0$
\begin{align}
 g_{uu}&\to\frac{1}{B^4(1+m^2B^2)^3\sin^2\theta},\\\nonumber 
 g_{tt}&\to-\frac{1+m^2B^2}{\sin^2\theta},\\\nonumber g_{t\varphi}&\to a(1+m^2B^2),\\\nonumber 
 g_{\varphi\varphi}&\to\frac{1-a^2B^2(1+m^2B^2)^2+m^2B^2\cos^2\theta}{B^2(1+m^2B^2)},\\\nonumber
 g_{\theta\theta}&\to\frac{1}{B^2(1+m^2B^2)P\sin^2\theta},\nonumber 
\end{align}
with $\det g\to-[B^8(1+m^2B^2)^4\sin^6\theta]^{-1}\neq0$. All components are finite and non-degenerate away from the poles, so $r=\infty$ is a regular timelike hypersurface at finite proper distance (in the BR limit it is $\Theta_{\rm{BR}}=\pi/2$ at finite $R_{\rm{BR}}$), consistent with the remark in Ref. \cite{PodolskyOvcharenko2025} that $r\to\infty$ is not the conformal infinity. 
\section{SPHERICAL NULL GEODESICS AND THE PHOTON REGION} 
\label{sec:spherical_geodesics}
\begin{figure*}[htbp]
    \centering
    \includegraphics[width=0.95\textwidth]{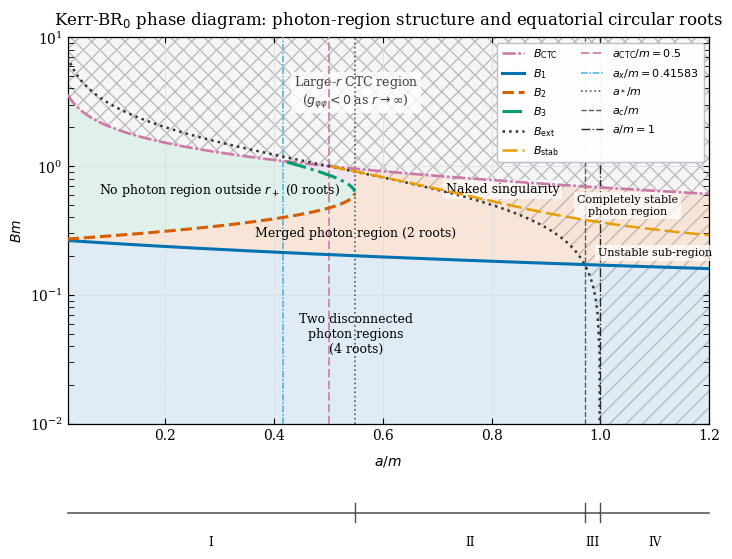}
    \caption{Phase diagram of the Kerr-BR$_0$ spacetime in the $(a/m,Bm)$ plane. The curves denote the critical fields $B_1$, $B_2$ and $B_3$, which delimit changes in the equatorial photon-orbit structure (Eq. \eqref{eq:Equatorial_circular_geodesics}), $B_{\rm ext}$ which labels the horizon existence, $B_{\rm CTC}$ marks causality and $B_{\rm stab}$ indicates radial stability. The resulting photon-region configurations are classified in Table~\ref{tab:spin_regimes}. The vertical dotted lines correspond to different critical spin values identified in Table \ref{tab:a_values}. For $a\to0$ both $B_1$ and $B_2$ tend to $(2-\sqrt3)/m$, the analytic value \eqref{eq:B_d} for the Schwarzschild--BR black hole (see Sec.~\ref{sec:static}). We do not identify $a_s$ on this figure as it sits very close to $a_{\rm CTC}$.}
    \label{fig:phase_diagram}
\end{figure*}
Spherical null geodesics are characterized by the conditions \cite{Teo2003}
\begin{equation} 
\mathcal R(r_{\rm c})=0,\qquad \mathcal R'(r_{\rm c})=0, \label{eq:Spherical_condition_R} 
\end{equation}
where $r_{\rm c}$ denotes the constant radial coordinate of the orbit. Solving the first condition for the separation constant gives 
\begin{equation}
\frac{K}{E^2}=\frac{X^2}{Q}, \quad X\equiv r^2+a^2-a\frac{L}{E},\quad E\ne0.
\label{eq:K_X}
\end{equation}
Substituting this expression into the second condition yields \begin{equation}
X\left(2rQ-\mathcal{D}X\right)=0,
\end{equation}
where
\begin{equation}
\mathcal{D}= \left[(1+kBr)kB+B^2r\right]\Delta -\left[m-(1+k^2-e^2/a^2)r\right]I.
\label{eq:D}
\end{equation}
The first solution, $X=0$, corresponds to
\begin{equation}
\frac{L}{E}=\frac{r^2+a^2}{a}, \qquad \frac{K}{E^2}=0.
\label{eq:Singularity_constants}
\end{equation}
However, the condition $\Theta\geq0$ requires $L/E=a\sin^2\theta$ when $K=0$. Combining this with Eq. \eqref{eq:Singularity_constants} gives
\begin{equation}
r^2+a^2\cos^2\theta=0,
\end{equation}
which, for $a\neq0$ and $r\geq0$, is satisfied only at $r=0,\theta=\pi/2$, corresponding to the ring singularity. Hence, this solution does not describe a physical spherical null orbit. The nontrivial solution is
\begin{equation}
X=\frac{2rQ}{\mathcal{D}}, \quad \mathcal{D}\ne0,
\label{eq:X_2}
\end{equation}
which determines the impact parameters of spherical null geodesics:
\begin{subequations}
    \begin{align}
\frac{L}{E} &=\frac{r^2+a^2}{a} -\frac{2rQ}{a\mathcal{D}},\qquad a\ne0,
\label{eq:Spherical_L}\\
\frac{K}{E^2} &=\frac{4r^2Q}{\mathcal{D}^2}.
\label{eq:Spherical_K}
\end{align}
\end{subequations}
The allowed polar motion is determined by $\Theta(\theta)\geq0$, which, for null geodesics, can be expressed as
\begin{equation}
P\sin^2\theta\frac{K}{E^2} -\left(a\sin^2\theta-\frac{L}{E}\right)^2 \geq0.
\label{eq:polar_inequality}
\end{equation}
The equality defines the polar turning points $\theta_{\rm min}$ and $\theta_{\rm max}$. The photon region is consequently obtained by taking the union of the allowed polar intervals of all spherical null geodesics, with their respective constants of motion given by Eqs. \eqref{eq:Spherical_L} and \eqref{eq:Spherical_K}. Equatorial circular null geodesics correspond to the special case in which the polar motion is confined to $\theta=\pi/2$.
\begin{table*}[t]
    \centering
    \small
    \caption{Open-interval classification for $B>0$ of the spherical photon region and equatorial circular photon-orbit structure for different spin regimes. The number of roots of Eq.~\eqref{eq:Equatorial_circular_geodesics} refers to equatorial null circular orbits for $r_+<r$ for black holes and $r_x<r$ for the naked singularity where $r_x$ is given by Eq. \eqref{eq:r_x}. The root structure column lists roots in increasing order of $r$, where $\uparrow$ denotes  co-rotation $(aL/E>0)$ while $\downarrow$ denotes counter-rotation $(aL/E<0)$. All intervals are restricted to $B<B_{\rm CTC}$. Regime I splits at $a_x\approx0.416\,m$ (where $B_3=B_{\rm CTC}$), at $a_{\rm CTC}$ (where $B_{\rm ext}=B_{\rm CTC}$) and at $a_s$ (where $B_{\rm stab}=B_{\rm CTC}$): Ia: $0<a<a_x$; Ib: $a_x<a<a_{\rm CTC}$; Ic: $a_{\rm CTC}<a<a_s$; Id: $a_s<a<a_*$. Regime II: $a_*<a<a_c$; Regime III: $a_c<a<1$; Regime IV: $1\le a/m$. The last column lists the sub-regimes in which a row occurs, and $\min(\cdot,\cdot)$ gives the upper limit applicable in the corresponding sub-regimes. Radial stability: with a horizon, four-root rows have an unstable inner and a stable outer band, and two-root rows a single band that is unstable at small $r$ and stable at large $r$. Without a horizon, four-root rows (III: $B_{\rm ext}<B<B_1$; IV: $B<B_1$) have an inner band stable below one marginal orbit and unstable above it, with a stable outer band. The spin regimes and the critical values of $B$ are shown in Fig. \ref{fig:phase_diagram}. The critical spin parameter values are provided in Table \ref{tab:a_values}.}
    \label{tab:spin_regimes}

    \begin{tabular}{c p{4.3cm}c c p{4.0cm} c}
        \hline
        Regime & Magnetic-field interval & Number of roots
        & Root structure & Photon Region Configuration & Sub-regimes \\
        \hline

        \multirow{6}{*}{I}& $B<B_1$ & 4 & $(\uparrow,\downarrow,\downarrow,\uparrow)$
        & Two disconnected regions. & Ia, Ib, Ic, Id\\
        & $B_1<B<B_2$ & 2 & $(\uparrow,\uparrow)$
        & Merged region. & Ia, Ib, Ic, Id\\
        & $B_2<B<\min(B_3,B_{\rm CTC})$ & 0 & $-$
        & No photon region. & Ia, Ib, Ic, Id\\
        & $B_3<B<\min(B_{\rm ext},B_{\rm CTC})$ & 2
        & $(\uparrow,\uparrow)$ & Merged region re-emerges. & Ib, Ic, Id\\
 & $B_{\rm ext}<B<\min(B_{\rm stab},B_{\rm CTC})$& 2& $(\uparrow,\uparrow)$ & Naked singularity; a radially unstable region flanked by two radially stable regions. &Ic, Id\\
        & $B_{\rm stab}<B<B_{\rm CTC}$ & 2 & $(\uparrow,\uparrow)$
        & A completely radially stable region.& Id\\

        \hline

        \multirow{4}{*}{II}
        & $B<B_1$ & 4 & $(\uparrow,\downarrow,\downarrow,\uparrow)$
        & Two disconnected regions. & -- \\
        & $B_1<B<B_{\rm ext}$ & 2 & $(\uparrow,\uparrow)$
        & Merged region. & -- \\
        & $B_{\rm ext}<B<B_{\rm stab}$ & 2 & $(\uparrow,\uparrow)$
        & Naked singularity; a radially unstable region flanked by two radially stable regions. & -- \\
        & $B_{\rm stab}<B<B_{\rm CTC}$ & 2 & $(\uparrow,\uparrow)$
        & A completely radially stable region. & -- \\

        \hline

        \multirow{4}{*}{III}
        & $B<B_{\rm ext}$ & 4 & $(\uparrow,\downarrow,\downarrow,\uparrow)$
        & Two disconnected regions. & -- \\
        & $B_{\rm ext}<B<B_1$ & 4 & $(\uparrow,\downarrow,\downarrow,\uparrow)$
        & Naked singularity; two disconnected regions. & -- \\
        & $B_1<B<B_{\rm stab}$ & 2 & $(\uparrow,\uparrow)$
        & A radially unstable region flanked by two radially stable regions. & -- \\
        & $B_{\rm stab}<B<B_{\rm CTC}$ & 2 & $(\uparrow,\uparrow)$
        & A completely radially stable region. & -- \\

        \hline

        \multirow{3}{*}{IV}
        & $B<B_1$ & 4 & $(\uparrow,\downarrow,\downarrow,\uparrow)$
        & Naked singularity; two disconnected regions. & -- \\
        & $B_1<B<B_{\rm stab}$ & 2 & $(\uparrow,\uparrow)$
        & A radially unstable region flanked by two radially stable regions. & -- \\
        & $B_{\rm stab}<B<B_{\rm CTC}$ & 2 & $(\uparrow,\uparrow)$
        & A completely radially stable region. & -- \\

        \hline
    \end{tabular}
\end{table*}
\subsection{Radial stability of spherical null geodesics}
The radial stability of a spherical null orbit at $r=r_{\rm c}$ is determined by the second derivative of the radial potential, evaluated at the orbit. With the convention adopted here, $R''(r_{\rm c})<0$ corresponds to radial stability, whereas $R''(r_{\rm c})>0$ indicates radial instability. The marginally stable case satisfies
\begin{equation}
\mathcal R''(r_{\rm c})=0.
\label{eq:marginal_stability}
\end{equation}
This criterion concerns radial perturbations only and does not establish stability against polar perturbations. Consequently, the photon region may contain both radially stable and unstable spherical null orbits.
\subsection{Static limit $a\to0$}
\label{sec:static}
As a consistency check we consider $a\to0$ with $e=0$, where the metric reduces to the Schwarzschild--BR black hole \cite{PodolskyOvcharenko2025,Ovcharenko2026} in the radial coordinate used here. Then $\rho=r$, $I=(1-mB^2r)^2+B^2r^2$ and $\Delta=(1+m^2B^2)r^2-2mr$. Since $\mathcal D=Q'/2$ (Eq.~\eqref{eq:D}), Eq.~\eqref{eq:X_2} gives $X=4rQ/Q'$, and $X=r^2$ yields
\begin{equation}
 rQ'(r)=4Q(r)\quad\Longleftrightarrow\quad \frac{d}{dr}\!\left(\frac{Q}{r^4}\right)=0,
 \qquad \frac{K}{E^2}=\frac{r^4}{Q}.
 \label{eq:static_cond}
\end{equation}
With $u=1/r$ and $w=u-mB^2$ one finds $Q/r^4=(w^2+B^2)(1-m^2B^2-2mw)$, so that Eq.  \eqref{eq:static_cond} becomes
\begin{align}
 0&=3m\,w^2-(1-m^2B^2)\,w+mB^2,\\\nonumber
 w_\pm&=\frac{(1-m^2B^2)\pm\sqrt{(1-m^2B^2)^2-12\,m^2B^2}}{6m}.
 \label{eq:static_roots}
\end{align}
The inner and outer photon spheres are $r_{\rm in}=1/(mB^2+w_+)$ and $r_{\rm out}=1/(mB^2+w_-)$. In the coordinate $r'=r/(1-mB^2r)$, both radii agree with Ref. \cite{Kutlu2026}; the outer branch also appears in Refs. \cite{Sharipov2026,AlBadawi2026}. They lie outside the horizon iff
\begin{equation}
 Bm\le B_d\equiv 2-\sqrt3\simeq0.2679 .
 \label{eq:B_d}
\end{equation}
For $B\to0$ one has $r_{\rm in}\to3m$ (Schwarzschild) and $r_{\rm out}\simeq1/(2mB^2)$; e.g. for $Bm=0.1$, $r_{\rm in}\simeq3.03\,m$ and $r_{\rm out}\simeq49\,m$. Both lie outside the horizon $r_h=2m/(1+m^2B^2)$.

For $a=0$, from Eq. \eqref{eq:K_X} one has $X=r^2$ for all $r$, hence $\mathcal R/(E^2r^4)=1-f(r)/f_c$ with $f\equiv Q/r^4$ and $f_c=f(r_c)$, so $\mathcal R''(r_c)=-E^2r_c^4f''(r_c)/f_c$.

As a function of $u$, $f$ is a cubic with negative leading coefficient; its larger-$u$ extremum (the inner orbit) is a maximum, hence radially unstable, and its smaller-$u$ extremum (the outer orbit) is a minimum, hence radially stable. The two orbits merge at $mB=2-\sqrt3$, at $r=(9+5\sqrt3)\,m/4\simeq4.42\,m$, and no spherical photon orbit exists in the exterior for larger $B$. The same discriminant appears in the innermost stable circular orbit (ISCO) of the Schwarzschild--BR black hole (cf. Eq. (31) of Ref. \cite{PodolskyOvcharenko2025}), with $m_0$ being the rest particle's mass
\begin{equation}
    L^2_{\rm ISCO}=\frac{12m^2m_0^2}{(1-B^2m^2)^2-12B^2m^2},
\end{equation}
which diverges at the critical field: the ISCO merges with the photon orbit (null limit). Finally, the critical fields $B_1$ and $B_2$ of Sec.~\ref{sec:critical_values} both tend to $(2-\sqrt3)/m$ as $a\to0$ (Fig.~\ref{fig:phase_diagram}), which provides an independent check of our numerical procedure.
\subsection{Bertotti--Robinson limit $m=a=0$}
\label{sec:BRlimit}
For $m=a=0$ one has $Q=r^2(1+B^2r^2)$, $X=r^2$, $\mathcal D=r+2B^2r^3$, and the radial potential \eqref{eq: R} becomes
\begin{equation}
 \mathcal R(r)=r^2\!\left[(E^2-B^2K)\,r^2-K\right].
 \label{eq:BR_R}
\end{equation}
The spherical-orbit condition \eqref{eq:Spherical_condition_R} reduces to $X(2rQ-\mathcal DX)=r^5$, which vanishes only at $r=0$ for any $B$. Hence \emph{the Bertotti--Robinson universe has no spherical photon orbits at $r>0$}.

Eq. \eqref{eq:BR_R} also implies that for $K>0,E^2>B^2K$, $R\ge0$ only in the region $r\ge r_{\min}=\sqrt{K/(E^2-B^2K)}$. For $K=0$, it is non-negative for all $r>0$. This agrees with the direct-product form (23) of Ref. \cite{Ovcharenko2026}, with $S^2$ radius $l_{\rm BR}=1/B$ for $a=0$. There a null geodesic satisfies
\begin{equation}
    \dot R_{\rm BR}^2=\mathcal E^2-(1+R_{\rm BR}^2/l_{\rm BR}^2)J^2/l_{\rm BR}^2,
\end{equation}
where $J$ is the total angular momentum on $S^2$ and $\mathcal E$ the energy of the ray. Radial motion is possible only if $J^2/\mathcal E^2\leq l_{\rm BR}^2$. The effective potential is monotonically increasing for $R_{\rm BR}>0$, with its only stationary point at the center $R_{\rm BR}=0$. Thus, there are no circular radial orbits away from the center.

Constant $r$ in this chart differs from constant $R_{\rm BR}$: a null ray with $J=\mathcal E l_{\rm BR}$ stays at $R_{\rm BR}=0$ and traverses a great circle of $S^2$. The absence of spherical orbits therefore refers to $r>0$ in the chart $(r,\theta)$.
\subsection{Equatorial circular null geodesics}
We now turn our attention to the null circular geodesics in the equatorial plane. Recall that the equatorial plane satisfies the $\Theta'(\theta)=0$ equation by symmetry. Using this and $\theta=\pi/2$ in Eq. \eqref{eq:Theta}, we get
\begin{equation}
    \frac{K}{E^2}=\left(a-\frac{L}{E}\right)^2.
\end{equation}
We get the values of these constants from the radial potential Eqs. \eqref{eq:Spherical_L} and \eqref{eq:Spherical_K}
\begin{align*}
    \frac{X^2}{Q}&=\left(a+\frac{X}{a}-\frac{r^2+a^2}{a}\right)^2,\\
    \frac{a^2 X^2}{Q}&=\left(X-r^2\right)^2.
\end{align*}
 Using $X$ from Eq. \eqref{eq:X_2} and simplifying
 \begin{equation}
     4r^2a^2Q=\Big[2rQ-\mathcal{D}r^2\Big]^2 
    \label{eq:Equatorial_circular_geodesics}
 \end{equation}
 $r =0,\theta=\pi/2 $ is the solution corresponding to the ring singularity that we have discussed before.

After factoring out the double root at $r^2=0$, this is a $6$th order polynomial in $r$. Solving this equation numerically for a given configuration of $(m, a, B, e)$, we identify that we have four, two or no real solutions in the domain of outer communication depending on the value of $B$. We identify these as
\begin{align}
     r_+<r_1<r_2<r_3<r_4,
 \end{align}
which exist on the boundaries of the spherical regions. They are situated at the intersection of the boundary of the photon region with the equatorial plane. For the case of $B\to0^+$, $r_{3,4}\to\infty$, while $r_1$ and $r_2$ reduce to the radii of the prograde and retrograde equatorial circular photon orbits of the Kerr spacetime, respectively \cite{Teo2003}. The photon regions are shown in Figs \ref{fig:Spherical_geodesics_a_0.45}--\ref{fig:Spherical_geodesics_a_1.0}.

In the horizonless regime, the root $r_1$ does not exist anymore and we have an additional equatorial root identified as $r_0$ in Figs \ref{fig:Roots_circular_orbit_a_0.6}--\ref{fig:Roots_circular_orbit_a_1.0}. For the black hole case, this root is behind the horizon. However, for $B_{\rm ext}<B$, it emerges into the domain of outer communication. For $B<B_1$, we have $r_0<r_2<r_3<r_4$ and for $B_1<B$, $r_0<r_4$.

\subsection{Critical magnetic fields and equatorial orbit structure}
\label{sec:critical_values}
The equatorial circular photon-orbit equation
\eqref{eq:Equatorial_circular_geodesics} can be written as
\begin{equation}
Z(r,B)=
\left[
2Q-r \mathcal{D}
\right]^2-4a^2Q=0.
\label{eq:Z}
\end{equation}
A bifurcation of the real roots occurs when $Z$ has a repeated root. Candidate critical magnetic fields for this bifurcation are therefore obtained from
\begin{equation}
\operatorname{Disc}_r Z(r,B)=0.
\end{equation}
For $m=1$, $e=0$, and $\beta=B^2$, the discriminant factorizes as
\begin{align}
\operatorname{Disc}_r Z(r,B)=&2^{14}a^8\beta^3(1+\beta)^6
[a(1+\beta)-1][a(1+\beta)+1]\nonumber\\
&\times[a^2\beta(1+\beta)-1]^4F(\beta,a),
\label{eq:discriminant_factorization}
\end{align}
where $F(\beta,a)$ is a polynomial of degree $21$ in $\beta$ and degree $16$ in $a$ and too lengthy to display here. The positive roots of $F$ define three candidate critical fields. For each candidate field $B_c$, we retain only
those for which the equations
\begin{equation}
    Z(r_c,B_c)=0,\qquad
    \partial_r Z(r_c,B_c)=0
\end{equation}
have the associated repeated root $r_c$, which is real and lies in the physical domain: $r_+<r_c$ when a horizon exists, and $r_x<r_c$, otherwise. We further impose the causality bound derived below. The surviving critical fields are denoted by $B_1<B_2<B_3$, in increasing order. The roots are first isolated numerically and then refined to arbitrary precision.

As identified in Eqs. (33)--(34) of Ref. \cite{Ovcharenko2026}, for $e=0$, the horizon exists iff
\begin{equation}
a\leq a_e(B)=\frac{m}{1+m^2B^2}.
\label{eq:a_e}
\end{equation}
Thus, for $a<m$, the extremal field is
\begin{equation}
B_{\rm ext}=\frac{1}{m}\sqrt{\frac{m}{a}-1},
\label{eq:B_ext}
\end{equation}
with a horizon present for $B\leq B_{\rm ext}$. For $m\le a$, no horizon exists for $B>0$.

For $e=0$, using $k=-mB$\footnote{Note the sign typo in Eq. (15) of Ref. \cite{Ovcharenko2026}, where the second term in the parenthesis should be positive.}, we have
\begin{align}
I-B^2\Delta&=1-a^2B^2(1+m^2B^2)=s^2,\\
\Omega^2&=(1-\cos^2\theta)I+\cos^2\theta s^2.
\end{align}
Since $I>0$, positivity of $\Omega^2$ throughout the angular domain requires $s^2>0$. The limiting field $B_\Omega$ is therefore determined by
\begin{equation}
a^2B_\Omega^2(1+m^2B_\Omega^2)=1,
\label{eq:s2_condition}
\end{equation}
or explicitly
\begin{equation}
B_\Omega=\frac{1}{m}
\sqrt{\frac{\sqrt{1+4(m/a)^2}-1}{2}}.
\end{equation}
The full angular regularity fails for $B_\Omega\le B$. Thus $B<B_\Omega$ is required.

A stronger restriction follows from the requirement that the axial Killing vector $\partial_\varphi$ remain spacelike in a neighbourhood of the $r\to\infty$ boundary. Since $\Omega^2>0$, the sign of $g_{\varphi\varphi}$ is the sign of
\begin{equation}
\tilde g_{\varphi\varphi}
=\frac{\sin^2\theta}{\rho^2}
\left[P(r^2+a^2)^2-a^2Q\sin^2\theta\right],
\quad
\tilde g_{\mu\nu}=\Omega^2g_{\mu\nu}.
\end{equation}
In the naked-singularity case, $B_{\rm ext}<B$, there is a small region around the ring singularity in which $\tilde g_{\varphi\varphi}<0$. At the equator, this region is approximately bounded by
\begin{equation}
r_x\simeq \frac{ma^2B^2} {2[1+a^2B^2(1+m^2B^2)]}.
\label{eq:r_x}
\end{equation}
We excise this region for all $\theta$ and treat null rays entering it as absorbed. Our discussion of the physical domain for naked singularities excludes $r\le r_x$. This is a modeling choice which affects the core capture in spin regimes III--IV and has implications for the skymaps in Sec. \ref{sec:full_sky_geodesic_classification}. The exact zero of $\mathcal N(r,0)$ is used in all numerics.

To establish the positivity of $\tilde g_{\varphi\varphi}$ outside this core, define
\begin{equation}
\mathcal N(r,\cos^2\theta) =P(r^2+a^2)^2-a^2Q(r)\sin^2\theta.
\end{equation}
Since $\mathcal N$ is linear in $\cos^2\theta\in[0,1]$, positivity for all angles is equivalent to positivity at the axis and equator. At the axis, the relevant factor is
\begin{equation}
1+B^2\mu^2=(1+m^2B^2)s^2>0
\label{eq:N_axis}
\end{equation}
which holds for $B<B_\Omega$. At the equator, positivity requires
\begin{equation}
\mathcal N(r,0)>0.
\end{equation}
For naked singularities satisfying $B<B_{\rm CTC}$, which requires $a>m/2$ (see Eq. \eqref{eq:a_CTC_ext}) and hence $mB<1$, we verify that $\mathcal N'(r,0)>0$ for all $r>0$ in Appendix \ref{app:N_prime}. Thus, $\mathcal N(r,0)$ has a unique positive root $r_x$, and $\tilde g_{\varphi\varphi}>0$ for $r_x<r$ at all angles. For the black hole regime, $\mathcal N>0$ for $r_+<r$. 

The absence of closed timelike curves in the retained region can be established more generally by exhibiting a time function. In particular, we have
\begin{equation}
    g^{tt}=-\frac{\Omega^2\mathcal N}{\rho^2 P Q}. 
\end{equation}
In the retained domain, \(\Omega^2>0\), \(P>0\), \(Q>0\), \(\rho^2>0\), and \(\mathcal N>0\). Consequently, \(g^{tt}<0\), so the gradient of \(t\) is timelike. Thus \(t\) is a time function in this region, and the retained spacetime is stably causal: it contains no closed causal curves.

This asymptotic condition gives the stronger upper bound
\begin{equation} 0\leq B<B_{\rm CTC}, \qquad aB_{\rm CTC}(1+m^2B_{\rm CTC}^2)=1. \label{eq:B_CTC_condition}
\end{equation}
For $B_{\rm CTC}<B$, the axial Killing vector becomes timelike near the equatorial plane at sufficiently large radius, so its closed orbits are closed timelike curves. Moreover, $B_{\rm CTC}<B_\Omega$ for all $a>0$, since at $B=B_{\rm CTC}$,
\begin{equation}
a^2B^2(1+m^2B^2) =\frac{1}{1+m^2B^2}<1.
\end{equation}
Consequently, the bound $B<B_{\rm CTC}$ also guarantees $\Omega^2>0$. We adopt this asymptotic causality bound throughout the parameter-space analysis.
The extremal-horizon and causality bounds coincide at
\begin{equation}
a_{\rm CTC}=0.5m.
\label{eq:a_CTC_ext}
\end{equation}
$B_{\rm CTC}$ intersects $B_3$ at
\begin{equation}
a_x\simeq0.41583m.
\end{equation}
This value is obtained by substituting $a=1/[B(1+B^2)]$ into the orbit equation \eqref{eq:Z} and requiring its discriminant with respect to $r$ to vanish. The resulting polynomial is given in Appendix~\ref{app:a_x}.

The three fields $B_1,B_2 \text{ and } B_3$ are the positive physical roots associated with $F(\beta,a)=0$ (see Eq. \eqref{eq:discriminant_factorization}). Their ordering relative to $B_{\rm ext}$ and $B_{\rm CTC}$ determines the orbit structure. We define $a_*$ by the merger of $B_2$ and $B_3$, and $a_c$ by the crossing $B_1=B_{\rm ext}$. For $m=1$, the latter condition is
\begin{equation}
F\left(\frac{1}{a_c}-1,a_c\right)=0,
\end{equation}
which gives
\begin{equation}
244a_c^3-891a_c^2+1080a_c-432=0.
\end{equation}
The relevant root is $a_c\simeq0.97124$ with the corresponding magnetic field $B_cm=0.17207$. The merger of $B_2$ and $B_3$ is determined by
\begin{equation}
\operatorname{Disc}_{\beta}F(\beta,a_*)=0,
\end{equation}
with the relevant root giving $a_*\simeq0.54802$ and $B_*m\simeq0.62236$. The corresponding polynomial is also provided in Appendix~\ref{app:a_*}.

\begin{figure*}[htbp]
    \centering

    \subfloat[Regime I. $a/m=0.45$%
    \label{fig:Roots_circular_orbit_a_0.45}]{%
        \includegraphics[width=0.48\textwidth]{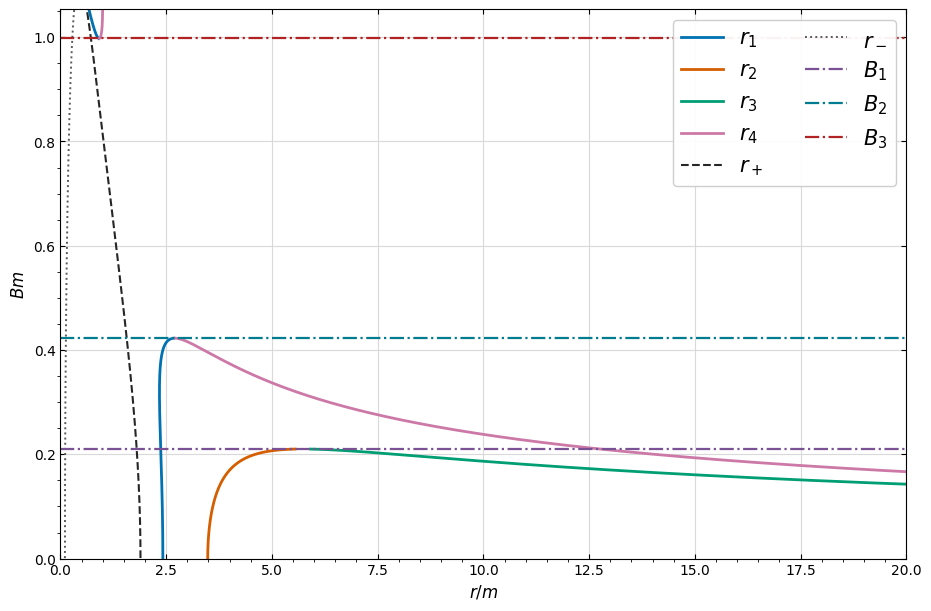}%
    }
    \hfill
    \subfloat[Regime II. $a/m=0.6$%
    \label{fig:Roots_circular_orbit_a_0.6}]{%
        \includegraphics[width=0.48\textwidth]{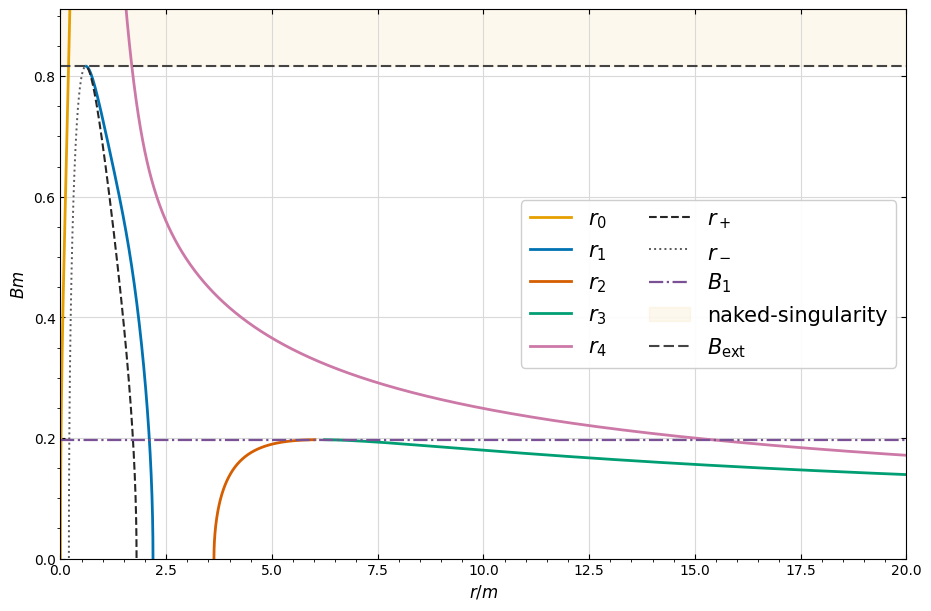}%
    }

    \vspace{0.3cm}

    \subfloat[Regime III. $a/m=0.98$%
    \label{fig:Roots_circular_orbit_a_0.98}]{%
        \includegraphics[width=0.48\textwidth]{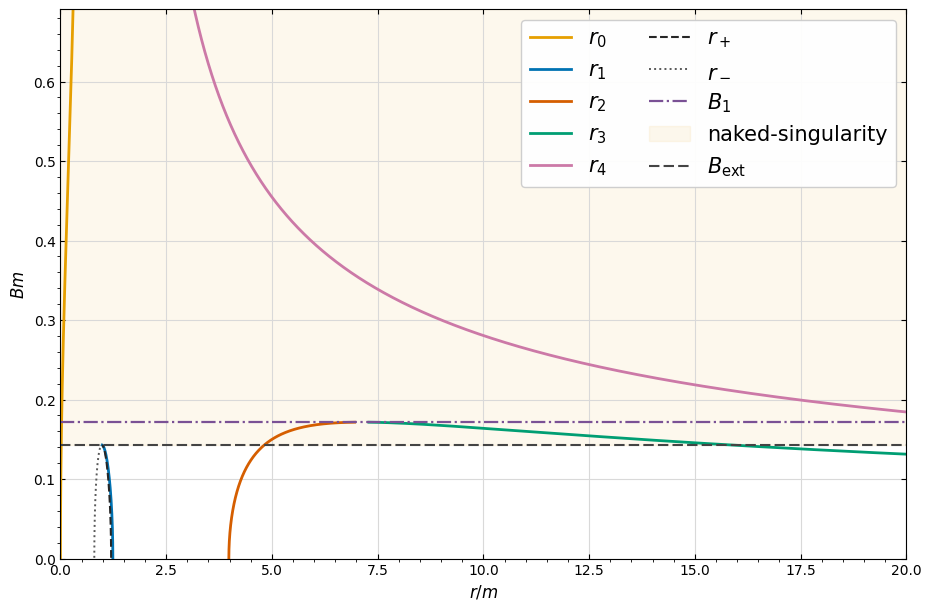}%
    }
    \hfill
    \subfloat[Regime IV. $a/m=1.0$%
    \label{fig:Roots_circular_orbit_a_1.0}]{%
        \includegraphics[width=0.48\textwidth]{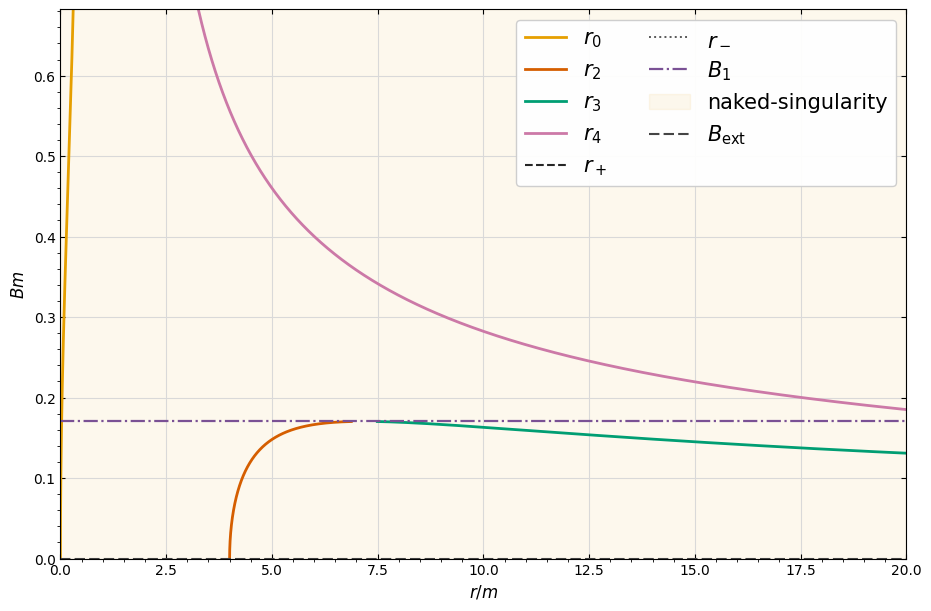}%
    }

    \caption{Real roots of the equatorial null circular orbit equation
    \eqref{eq:Equatorial_circular_geodesics} for $e=0$ and different
    values of $a/m$. The horizontal lines correspond to the critical magnetic field values (see Sec. \ref{sec:critical_values}). The respective critical magnetic field values for these spin values are mentioned in Table \ref{tab:critical_values}. $B>B_{\rm ext}$ corresponds to the naked singularity regime.}
    \label{fig:Equatorial_roots}
\end{figure*}

The parameter space is therefore divided into four spin regimes:
\begin{align}
\mathrm{I}:&\quad 0<a<a_*,
&
\mathrm{II}:&\quad a_*<a<a_c,
\nonumber\\
\mathrm{III}:&\quad a_c<a<m,
&
\mathrm{IV}:&\quad m< a.
\end{align}
Regime I is further divided at $a_x$, $a_{\rm{CTC}}$ and $a_s$, since the orderings of $B_3$, $B_{\rm CTC}$, and $B_{\rm ext}$ change at these values. The resulting root structures and photon-region configurations are summarized in Table~\ref{tab:spin_regimes}. Representative examples are shown in Fig.~\ref{fig:Equatorial_roots}.

We also define a critical field $B_{\rm stab}$ that marks the disappearance of the radially unstable part of the spherical photon-orbit family in the horizonless domain $B_{\rm ext}<B$. The radial stability of a spherical orbit at $r=r_c$ is determined by $\mathcal R''(r_c)$, evaluated subject to $\mathcal R(r_c)=\mathcal R'(r_c)=0$. With our convention, $\mathcal R''>0$ corresponds to radial instability and $\mathcal R''<0$ to radial stability. Along the spherical-orbit family, the condition $\mathcal R''=0$ is equivalent to
\begin{equation}
G(r;B)\equiv r^2Q'^2+2rQQ'-2r^2QQ''=0,
\label{eq:G}
\end{equation}
with $\mathcal R''>0$ when $G>0$. We identify $B_{\rm stab}$ with the physical zero of $\operatorname{Disc}_rG$ at which a double root of $G$ occurs within the photon region and the radially unstable part of the family disappears. The discriminant zero at $B_{\rm ext}$ is excluded.

For $B_{\rm ext}<B$, the horizon is absent, and the photon-orbit branch that was previously hidden behind the horizon becomes part of the physical radial domain. It joins the outer photon region, producing a connected photon region in the corresponding parameter range.

We identify another critical spin $a_s$ corresponding to the value at which this curve meets the causality bound~\eqref{eq:B_CTC_condition}: 
\begin{equation}
B_{\rm stab}(a_s)=B_{\rm CTC}(a_s),\quad a_s B_{\rm CTC}\,(1+B_{\rm CTC}^2)=1 .
\label{eq:as_def}
\end{equation}
Equivalently, $a_s$ is the spin at which the system $G=\partial_r G=0$ and $aB(1+B^2)=1$ has a solution with the respective $r$ value in the photon region. For $a\le a_s$ no double root of $G$ occurs for $B<B_{\rm CTC}$, so for $a_{\rm CTC}<a\le a_s$ the radially unstable subset persists up to $B_{\rm CTC}$ and the completely stable configuration is absent. For $a_s<a<a_*$ one has $B_{\rm ext}<B_{\rm stab}<B_{\rm CTC}$. We find

\begin{equation}
    a_s/m=0.501296054,
\end{equation}
with the intersection at $B_s\equiv B_{\rm stab}(a_s)=B_{\rm CTC}(a_s)=0.998706041/m$. The explicit evaluation for $a_s$ is given in Appendix \ref{app:a_s}.

For $B_{\rm ext}<B<B_{\rm stab}$, the photon region contains a radially unstable subset bounded by two radially stable subsets as shown in Fig. \ref{fig:Spherical_geodesics_a_0.98}. Accordingly, at fixed $B$ in this interval, there can be up to two marginally stable spherical-orbit radii satisfying $\mathcal R''(r)=0$, which delimit the unstable subset. As $B$ approaches $B_{\rm stab}$, these two radii coalesce and the unstable subset disappears (see Fig. \ref{fig:Spherical_geodesics_a_1.0}). Thus, $B_{\rm stab}$ separates configurations containing radially unstable spherical photon orbits from those in which the spherical photon orbits are radially stable throughout. For $a/m=0.98$, we find $B_{\rm stab}m\simeq0.37705$. The critical values of $B$ for the different spin regimes are listed in Table~\ref{tab:critical_values}.


To establish that the equatorial radial criterion captures the full spherical-orbit structure, we show that an allowed polar motion necessarily includes the equatorial plane. Introduce $y=\cos^2\theta$, $\delta=B^2\mu^2$, and define
\begin{equation}
    H(y)=\frac{(1-y)\Theta}{K}
    =(1+\delta y)(1-y)
    -\frac{(L-aE+aEy)^2}{K}.
\end{equation}
For $a>0$, $r>0$, and $Q>0$, the normalization in Eq.~\eqref{eq:sph_uniform} gives $K>0$. Using $\mathcal D=Q'/2$, one obtains
\begin{equation}
    H(0)=-\frac{Z}{4a^2Q},\quad
    H(1)=-\frac{L^2}{K},\quad
    H'(0)=\delta-1+\frac{\mathcal D}{r}-\frac{\mathcal D^2}{2Q}.
\end{equation}
In the dimensionless variables of Appendix \ref{app:critical_spin_values}, with $\beta=B^2$, $c=1+\beta$, $x=cr-1$, and $h=1-a^2c^2$, this last expression becomes
\begin{equation}
    H'(0)=
    -\frac{1-\delta+2\beta x^2}{1+x}
    -\frac{(1+\delta)^2x^2}{2c^2Q}<0.
\end{equation}
Here $1-\delta+2\beta x^2 =1+\beta(x^2-h)+\beta x^2>0$ and $1+x=cr>0$. Moreover, $H$ is a quadratic polynomial. If $H(0)<0$, concavity together with $H'(0)<0$, or convexity together with $H(1)\leq0$, implies that $H$ remains negative for $0<y<1$. Thus no allowed polar motion exists. Conversely, $H(0)\geq0$ allows the equatorial plane. Consequently, the condition for an allowed spherical orbit is precisely $Z\leq0$.

\begin{table*}[htbp]
\centering
\caption{Critical values for different spin parameter $a$ values with ``DNE" meaning the critical value does not exist in the relevant domain while for $a=0.05$, $B_3$ exceeds $B_{\rm{CTC}}$.}
\label{tab:critical_values}
\begin{tabular}{c c c c c c c}
\hline
$a/m$ & $B_1m$ & $B_2m$
& $B_3m$ & $B_{\rm{ext}}m$ & $B_{\rm{CTC}}m$ & $B_{\rm{stab}}m$\\ \hline
$0.05$ &  $0.25943$& $0.27729$ & $>B_{\rm{CTC}}$& $4.35890$ & $2.5917$ & DNE\\\hline
$0.45$ &  $0.21018$& $ 0.42268$& $ 0.99749$& $1.10554$& $1.05338$ & DNE\\\hline
$0.50$ &  $0.20561$& $0.47209$ & $0.85312$& $1.0$& $1.0$ & DNE \\\hline
$0.52$ &  $0.20385$& $0.50265$ & $0.78790$& $0.96077$& $0.98049$ & $0.96234$\\\hline
$0.55$ & $0.20128$& DNE &DNE & $0.9045$ &$0.9529$ & $0.90669$ \\\hline
$0.60$ & $0.19717$ & DNE& DNE&$0.81650$ & $0.9109$ & $0.82016$\\\hline
$0.98$ & $0.17157$ & DNE& DNE&$0.14286$ & $0.6908$ & $0.37705$\\\hline
$1.0$ & $0.17044$ & DNE& DNE&$0.0$ & $0.6823$ & $0.36587$\\\hline
\end{tabular}
\end{table*}
\begin{table*}[ht]
    \centering
     \caption{Critical spin values defining the boundaries between the different spin regimes in the parameter space. All except $a_s$ are represented by vertical dotted lines in Fig. \ref{fig:phase_diagram}.}
   \begin{tabular}{c c c l}
    \hline
    Critical spin & $a/m$ & $Bm$ & Defining condition\\
    \hline
    $a_x$ & $0.41583$ & $1.09432$ &
    Intersection of $B_{\rm CTC}$ and $B_3$.\\
    $a_{\rm CTC}$ & $0.50000$ & $1.00000$ &
    Intersection of $B_{\rm CTC}$ and $B_{\rm ext}$.\\
    $a_s$& $0.50130$ & $0.99871$ &
    Intersection of $B_{\rm CTC}$ and $B_{\rm stab}$.\\
    $a_*$ & $0.54802$ & $0.62236$ &
    Merger of $B_2$ and $B_3$.\\
    $a_c$ & $0.97124$ & $0.17207$ &
    Intersection of $B_{\rm ext}$ and $B_1$.\\
    \hline
\end{tabular}
    \label{tab:a_values}
\end{table*}
\subsection{Zero-energy spherical orbits}
\label{sec:zeroE}
We discuss another family of spherical photon orbits without dividing by the energy \cite{Charbulak2018}. For $e=0$ naked singularity regime, we can write
\begin{align}
    \Delta(r)&=(1+m^2B^2)\left[(r-r_m)^2+a^2-r_m^2\right],\\
    I(r)&=B^2(1+m^2B^2)(r-r_m)^2+\frac{1}{1+m^2B^2},
\end{align}
where $r_m=m/(1+m^2B^2)$. Since both $I$ and $\Delta$ are even functions of $x\equiv r-r_m$, their product $Q=I\Delta$ is also purely even in $x$. Therefore, $\mathcal D(r_m)=Q'(r_m)/2=0$ identically. 

Let $\mathcal{A}\equiv (r^2+a^2)E-aL$. In terms of $(E,L,K)$, without dividing by $E$, the spherical-orbit conditions $\mathcal{R}=\mathcal{R}'=0$ read
\begin{equation}
  \mathcal{A}^2=QK,\qquad 4rE\,\mathcal{A}=Q'K,
  \label{eq:sph_hom}
\end{equation}
where $\mathcal{R}'=4rE\mathcal{A}-Q'K$ at fixed constants of motion.

Three cases arise. 
\begin{enumerate}
    \item $\mathcal{A}=0$ which corresponds to the ring singularity of Eq. \eqref{eq:Singularity_constants}.
    \item $\mathcal{A}\neq0,Q'(r_c)\neq0$ which corresponds to the solutions of Eqs. \eqref{eq:Spherical_L}--\eqref{eq:Spherical_K}.
    \item $\mathcal{A}\neq0,Q'(r_c)=0$ forces $E=0$. The pair  is not defined ($X\to\infty$ in Eq.~\eqref{eq:X_2}), so this family is lost when one divides by $E$.
\end{enumerate}

Up to the rescaling $(E,L,K)\mapsto(\lambda E,\lambda L,\lambda^2K)$, cases 2 and 3 are described uniformly by
\begin{equation}
  E=aQ',\quad L=(r^2+a^2)Q'-4rQ,\quad K=16a^2r^2Q,
  \label{eq:sph_uniform}
\end{equation}
where $\mathcal{A}=4arQ$. The choice $\mathcal{A}>0$ selects the future-directed branch.

For $E=0$ we have $K=a^2L^2/Q(r_m)$ with $L\neq0$. Restoring $m$, at $r=r_m$
\begin{align}
  Q(r_m)&=a^2-\frac{m^2}{(1+m^2B^2)^2}>0,\\
  \frac{K}{L^2}&=\frac{a^2}{Q(r_m)}=\frac{a^2(1+m^2B^2)^2}{a^2(1+m^2B^2)^2-m^2}>1,\\\
  L&=-4r_mQ(r_m)<0,
\end{align}
where the sign of $L$ follows from the orientation $\mathcal{A}=-aL>0$.

\paragraph{Admissibility.}
The orbit lies outside the excised core, $r_x$. $N(r_m,0)=r_m^4+3a^2r_m^2>0$. Since $N(r,0)$ is strictly increasing (Appendix \ref{app:N_prime}), $r_x<r_m$ exactly.
For $E=0$ the polar condition $\Theta\ge0$ becomes, with $y=\cos^2\theta$,
\begin{equation}
  (1+B^2\mu^2y)(1-y)\ \ge\frac{L^2}{K}=1-\frac{m^2}{a^2(1+m^2B^2)^2}.
\end{equation}
Since $K/L^2>1$, it holds at $y=0$, so the equatorial plane is allowed. With $\alpha=-B^2\mu^2>0$ and $A=m/[a(1+m^2B^2)]$, the allowed range is $0\le y\le y_-$, where
\begin{equation}
  y_-=\frac{1+\alpha-\sqrt{(1+\alpha)^2-4\alpha A^2}}{2\alpha}<1 ,
\end{equation}
so, $\theta_{\min}=\arccos\sqrt{y_-}$ and the orbit oscillates in $\theta_{\min}\le\theta\le\pi-\theta_{\min}$.

\paragraph{Radial stability.}
At $E=0$, $\mathcal{R}''=-Q''K$. Since for the horizonless case, $\mu^2<0$, $Q''(r_m)=2(1-B^2\mu^2)>0$,
\begin{equation}
  \mathcal{R}''(r_m)=-2\,(1-B^2\mu^2)\,K<0 ,
\end{equation}
so the orbit is radially stable. Equivalently, $G=-2r_m^2QQ''<0$ in Eq.~\eqref{eq:G}. Moreover $r_m=a_e(B)$ (Eq.~\eqref{eq:a_e}): the zero-energy orbit sits at the radius of the would-be extremal horizon, and $Q(r_m)=a^2-a_e^2>0$ is equivalent to the absence of a horizon. For $r<r_m$ the future-directed branch \eqref{eq:sph_uniform} has $E=aQ'<0$ (negative-energy photon orbits); for $r>r_m$, $E>0$.

\paragraph{Role in the photon-region structure.}
The orbit lies inside the radially stable band of the horizonless photon region. It is the point where the sign of $E$ along the family changes ($\operatorname{sgn}E=\operatorname{sgn}x$), so the arrows $\uparrow/\downarrow$ ($\operatorname{sgn}(aL/E)$) of Table~I are not defined there. It adds no new equatorial endpoint to Eq.~\eqref{eq:Equatorial_circular_geodesics}. For $B\to0$ it requires $m<a$ and reduces to $r_m=m$. For Fig. \ref{fig:Spherical_geodesics_a_0.98}, with $Bm=0.19$, $r_m=0.965158$ and Fig. \ref{fig:Spherical_geodesics_a_1.0} with $Bm=0.45$, $r_m=0.831601$.
\section{MORPHOLOGY AND STABILITY OF THE PHOTON REGION}
\label{sec:morphology}
\begin{figure*}[htbp]
    \centering

    \subfloat[Regime I. Two disconnected photon regions.%
    \label{fig:Spherical_geodesics_a_0.45}]{%
        \includegraphics[width=0.48\textwidth]{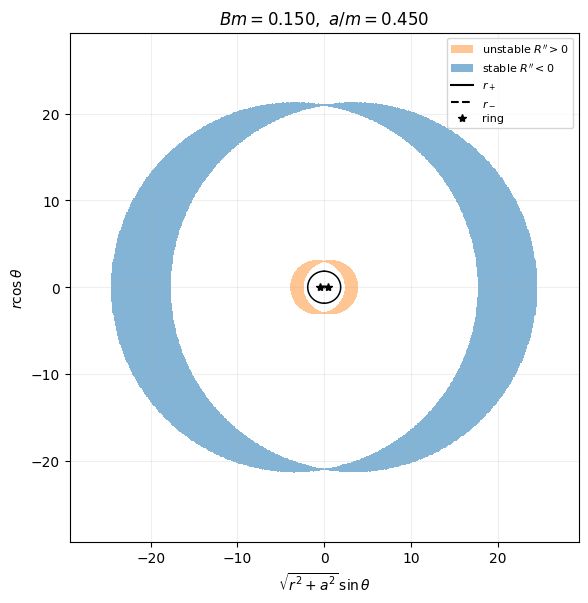}%
    }
    \hfill
    \subfloat[Regime II. A single connected region.%
    \label{fig:Spherical_geodesics_a_0.6}]{%
        \includegraphics[width=0.48\textwidth]{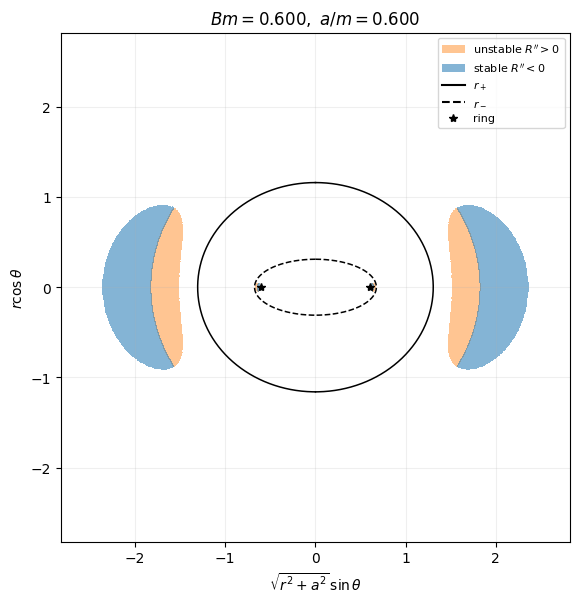}%
    }

    \vspace{0.3cm}

    \subfloat[Regime III. Naked singularity, mixed radial stability.%
    \label{fig:Spherical_geodesics_a_0.98}]{%
        \includegraphics[width=0.48\textwidth]{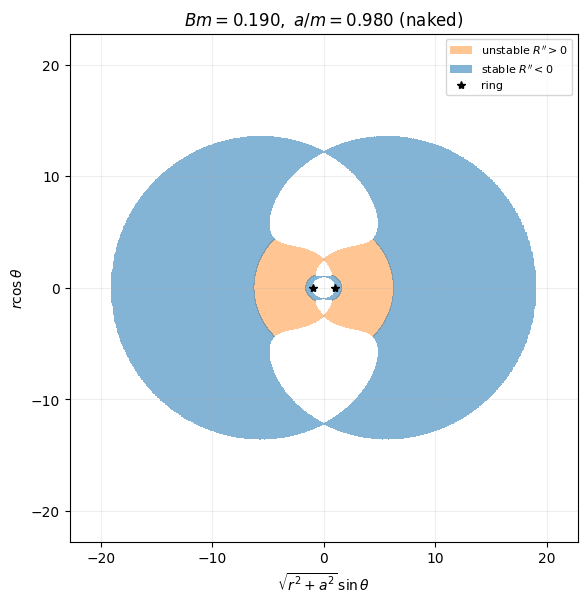}%
    }
    \hfill
    \subfloat[Regime IV. A single completely radially stable region.%
    \label{fig:Spherical_geodesics_a_1.0}]{%
        \includegraphics[width=0.48\textwidth]{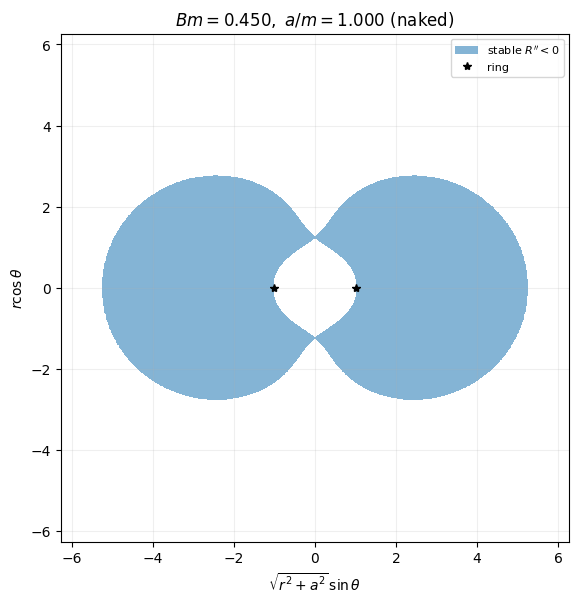}%
    }

    \caption{Photon regions plotted for the four spin regimes for the axes $\sqrt{r^2+a^2}\sin\theta$ and $r\cos\theta$. Panel (a) corresponding to $B<B_1$ is common to all four regimes while panel (b) corresponding to $B_1<B<B_{\rm{ext}}$ is a feature of regime II while regime I demonstrates a similar feature with $B_1<B<B_2$. For panel (c) we choose the naked singularity case of $B_{\rm{ext}}<B<B_{\rm{stab}}$ with a radially unstable photon region sandwiched between the two stable regions as described in Sec.\ref{sec:critical_values}. Panel (d) corresponds to the horizonless, completely radially stable case with $B_{\rm{stab}}<B<B_{\rm{CTC}}$.}
    \label{fig:Spherical_geodesics}
\end{figure*}
The photon-region morphology is determined by the spherical-orbit constants in Eqs. \eqref{eq:Spherical_L} and \eqref{eq:Spherical_K}, together with the polar admissibility condition \eqref{eq:polar_inequality}. In particular, a real solution of the radial spherical-orbit conditions \eqref{eq:Spherical_condition_R} is not sufficient on its own: the corresponding value of $K/E^2$ must also allow a non-empty interval of polar motion. The equatorial circular-orbit equation \eqref{eq:Equatorial_circular_geodesics} is useful for tracking changes in this structure because its physically admissible real roots mark intersections of the photon-region boundary with the equatorial plane.

The derivation below uses \(E\neq0\). Spherical null geodesics with \(E=0\) are included separately by applying the unnormalized radial conditions together with the future-directed condition \eqref{eq:sph_uniform} and the angular admissibility condition \eqref{eq:Theta}.

For $e=0$ and $a<a_*$, two disconnected photon regions occur for $B<B_1$. As $B$ passes through $B_1$, the relevant equatorial roots $r_2$ and $r_3$ cease to be real, and the two regions join into a single connected photon region in the interval $B_1<B<B_2$. The orange shaded region in Fig. \ref{fig:phase_diagram} represents this case. For $B_2<B<\min(B_3,B_{\rm CTC})$, there are no spherical null geodesics in the exterior domain $r_+<r$, and hence no exterior photon region. A single connected region reappears for $B_3<B<\rm{min}(B_{\rm ext},B_{\rm CTC})$ (Table \ref{tab:spin_regimes}). These statements concern the exterior of the black-hole horizon; once $B_{\rm ext}<B$, the horizon is absent and the physical radial domain instead begins outside the excised core, $r_x<r$. This case is represented by the diagonally hatched region in Fig. \ref{fig:phase_diagram} for $a_{\rm CTC}<a$ where $B_{\rm ext}<B<B_{\rm CTC}$. The root structure and photon-region morphology then depend on the spin regime, as summarized in Table \ref{tab:spin_regimes} and illustrated in Figs.~\ref{fig:Spherical_geodesics_a_0.45}--\ref{fig:Spherical_geodesics_a_1.0}.

The ordering and even the existence of the critical fields $B_1$, $B_2$, $B_3$, and $B_{\rm ext}$ depend on $a/m$. In particular, the $B_2$ and $B_3$ pair disappears at $a=a_*$, while the ordering of $B_1$ and $B_{\rm ext}$ changes at $a=a_c$. For spins above this crossing, a horizon can disappear before the two equatorial roots associated with the merger become complex; the resulting naked-singularity configurations can therefore contain more than one disconnected photon region. Moreover, radial stability can vary within a connected photon region. The field $B_{\rm stab}$ marks the disappearance of its radially unstable subset, leaving only radially stable spherical orbits for larger admissible $B$. Thus, connectedness of the photon region and radial stability are distinct properties and should not be conflated.

The phase diagram in Fig. \ref{fig:phase_diagram} summarizes these changes. It is bounded by several critical magnetic fields with distinct physical interpretations. The fields $B_1$, $B_2$, and $B_3$ are the positive physical roots of $F(\beta,a)=0$ and mark changes in the equatorial circular photon-orbit structure. The field $B_{\rm ext}$ separates configurations with and without an event horizon, while $B_{\rm CTC}$ gives the upper causality bound. Finally, $B_{\rm stab}$ marks the disappearance of the radially unstable subset of the spherical photon-orbit family. The corresponding orbit configurations in the intervals bounded by these critical fields are summarized in Table~\ref{tab:spin_regimes}. The representative configurations in Figs.~\ref{fig:Spherical_geodesics_a_0.45}--\ref{fig:Spherical_geodesics_a_1.0} show the allowed spherical-orbit domains for the four spin regimes.
\section{FULL-SKY GEODESIC CLASSIFICATION}
\label{sec:full_sky_geodesic_classification}
We now classify the null geodesics over the entire celestial sphere of a finite-distance observer. For each local photon direction, we determine the corresponding conserved quantities and use the radial potential \eqref{eq: R} to identify the fate of the associated past-directed ray.
\subsection{Observer, celestial coordinates and critical curve}
We consider a zero-angular momentum observer (ZAMO) with four-velocity
\begin{equation}
u=\frac{1}{N}\left(\partial_t+\omega_Z\partial_\varphi\right),
\end{equation}
where
\begin{equation}
N^2=-\tilde g_{tt}
+\frac{\tilde g_{t\varphi}^2}{\tilde g_{\varphi\varphi}},
\qquad
\omega_Z=-\frac{\tilde g_{t\varphi}}
{\tilde g_{\varphi\varphi}},
\qquad
\tilde g_{\mu\nu}=\Omega^2g_{\mu\nu}.
\end{equation}
The ZAMO frame is well defined at the observer provided that $\tilde g_{\varphi\varphi}>0$ and $Q>0$. Since null trajectories and their locally measured celestial directions are invariant under conformal transformations, we construct the observer's orthonormal frame using the conformally related metric $\tilde g_{\mu\nu}$. The resulting frame is normalized with respect to $\tilde g_{\mu\nu}$, while the corresponding physical observer is obtained by the appropriate conformal rescaling.

In the local orthonormal frame, we normalize the photon energy to unity and write its momentum as
\begin{equation}
p^{(a)}=\left(1,n^{(r)},n^{(\theta)},n^{(\varphi)}\right),
\qquad
\left|\mathbf n\right|=1.
\end{equation}
We parameterize the unit direction vector by
\begin{subequations}
\begin{align}
n^{(r)}&=\cos\vartheta_Z,
\label{eq:n_r}\\
n^{(\theta)}&=-\sin\vartheta_Z\cos\psi_Z,
\label{eq:n_theta}\\
n^{(\varphi)}&=\sin\vartheta_Z\sin\psi_Z.
\label{eq:n_varphi}
\end{align}
\end{subequations}
Here $(\vartheta_Z,\psi_Z)$ specify the local photon direction. Since we trace the rays backwards, their initial tangent is obtained by reversing the photon momentum, $p^\mu\mapsto-p^\mu$. This reverses the signs of $E$, $L$, and $p_\theta$, but leaves the ratios $L/E$ and $K/E^2$ unchanged. In particular, the initial radial direction of the backward ray is opposite to $n^{(r)}$.

The local momentum components determine the conserved angular momentum and polar momentum:
\begin{align}
L&=\sqrt{\tilde g_{\varphi\varphi}}\,n^{(\varphi)},\\
p_\theta&=\sqrt{\tilde g_{\theta\theta}}\,n^{(\theta)}
=\frac{\rho}{\sqrt P}\,n^{(\theta)}.
\end{align}
The locally measured energy satisfies
\begin{equation}
E_{\rm ZAMO}=-p_\mu u^\mu
=\frac{E-\omega_Z L}{N}.
\end{equation}
With $E_{\rm ZAMO}=1$, we obtain
\begin{equation}
E=N+\omega_Z L.
\end{equation}
It is therefore convenient to introduce the normalized angular momentum
\begin{equation}
\ell\equiv\frac{L}{E}
=\frac{\sqrt{\tilde g_{\varphi\varphi}}\,n^{(\varphi)}}
{N+\omega_Z\sqrt{\tilde g_{\varphi\varphi}}\,n^{(\varphi)}}.
\end{equation}
The separation constant follows from the angular part of the Hamilton--Jacobi equation:
\begin{equation}
K=Pp_\theta^2+
\frac{(L-aE\sin^2\theta)^2}{P\sin^2\theta}.
\end{equation}
Consequently, its normalized counterpart is
\begin{equation}
\kappa\equiv\frac{K}{E^2}
=P\left(\frac{p_\theta}{E}\right)^2
+\frac{(\ell-a\sin^2\theta)^2}
{P\sin^2\theta}.
\end{equation}
All observers satisfy $Q(r_o)>a^2P\sin^2\theta_o$ (outside the ergoregion, $\tilde g_{tt}<0$). Since $N^2-\omega_Z^2\tilde g_{\phi\phi}=-\tilde g_{tt}>0$, $E=N+\omega_ZL>0$ for every direction. All metric functions and local quantities in these expressions are evaluated at the observer's position. We can invert the sky directions and obtain
\begin{align*}
     n^{(\varphi)}&=\frac{\ell\,N}{\sqrt{\tilde g_{\varphi\varphi}}\,(1-\omega_Z\ell)}\\
n^{(\theta)}&=\pm\frac{N}{\rho(1-\omega_Z\ell)}\sqrt{\kappa-\frac{(\ell-a\sin^2\theta)^2}{P\sin^2\theta}}\\
n^{(r)}&=\pm\frac{N\sqrt{\hat{\mathcal R}}}{\rho\sqrt{Q}\,(1-\omega_Z\ell)},
\end{align*}
with $\hat{\mathcal R}=\mathcal{R}/E^2$. Using these relations, we can obtain the celestial coordinates of a ZAMO by inverting the relations in Eqs. \eqref{eq:n_r}--\eqref{eq:n_varphi}.

The critical curve is the set of directions asymptotic to the radial value $r_c\in(r_{\rm in},r_L]$ with $\hat{\mathcal R}=(r-r_c)^2P_2(r)$, where $P_2>0$ on the path from $r_o$ to $r_c$, allowing one reflection, with $P_2(r_c)>0$ and $(\ell,\kappa)$ given by Eqs.~\eqref{eq:Spherical_L}--\eqref{eq:Spherical_K}. The Carter-observer celestial sphere expressions, Eqs.~\eqref{eq:Theta_C}--\eqref{eq:psi_C}, and their relation to the ZAMO frame via Eqs.~\eqref{eq:rel_velocity}--\eqref{eq:nC_theta} are given in Appendix~\ref{app:shadow}.
\subsection{Observer and source placement}
\label{sec:Obs_src_placement}
The circumferential radius of equatorial circles is $\varrho(r)=C\sqrt{g_{\phi\phi}(r,\pi/2)}$ with $C=1/(1+B^2\mu^2)$. We denote the outermost local maximum of $\varrho$ by $r_\star$ and its height by $\varrho_\star\equiv\varrho(r_\star)$. For $a=0$: $r_\star=1/(mB^2)$, $\varrho_\star=C/B$.  We define a reduced radius
\begin{align*}
    r'\equiv \frac{r}{1+kBr},
\end{align*}
such that for $r\to r_\star$, $r'\to\infty$ for $a=0$. For rotating configurations, we determine $r_\star$ directly as the outermost local maximum $\varrho_{\star}$, without identifying it with the pole of this particular coordinate transformation. $\varrho$ decreases again for $r_\star<r$, i.e. one is beyond the equator of the $S^2$-like throat. Since $r=\infty$ is not an asymptotic region (Sec. \ref{sec:radial_confinement}), neither the observer nor the sources can be placed ``at infinity'' as in Kerr. 
We place the sources on the sphere $r_L=r_\star$. This is a screen, not an asymptotic region: its proper distance from the observer $d_{o\to L}$ calculated by
\begin{equation}
    d_{r_1\to r_2} = \int_{r_1}^{r_2}\sqrt{g_{rr}}dr,\qquad\theta=\pi/2,
\end{equation}
is provided in Table \ref{tab:panels}. This integral has a closed form
 \begin{equation}
\begin{aligned}
d_{r_1\to r_2} ={}&
\frac{1}{\sqrt{(1+B^2)w_0}}
\Bigg[
\frac{1}{2}\log\Bigg|\frac{\sqrt{x^2-h}+x\sqrt{w_0}}{\sqrt{x^2-h}-x\sqrt{w_0}}\Bigg|\\
&+\frac{1}{B}\tan^{-1}\Bigg(B\sqrt{\frac{x^2-h}{w_0}}\Bigg)
\Bigg]\Bigg|_{r_1}^{r_2}.
\end{aligned}
\end{equation}
where $x=(1+B^2)r-1$, $h=1-a^2(1+B^2)^2$ and $w_0=1+B^2h$.

$h=0$ corresponds to the advent of the naked singularity regime. The expression thus becomes
\begin{equation*}
    d_{r_1\to r_2} ={}
\frac{1}{\sqrt{1+B^2}}
\Bigg[
\log\left|\frac{x}{\sqrt{1+B^2x^2}}\right|
+\frac{1}{B}\tan^{-1}(Bx)
\Bigg]\Bigg|_{r_1}^{r_2}.
\end{equation*}
For $B=0$ we get
\begin{equation*}
    d_{r_1\to r_2} =\sqrt{x^2+a^2-1}+\log\Big|\sqrt{x^2+a^2-1}+x\Big|\Big|_{r_1}^{r_2},
\end{equation*}
where $x=r-1$.

We also report $d_{\rm in \to o}$, the proper distance from $r_{\rm in}$ to the observer at $r_o$.
We place the observer at
\begin{equation*}
  r_o=\max\{r\in(r_{\rm in},r_\star):\ \varrho(r)=0.9\varrho_\star,\ \varrho'(r)>0\},
\end{equation*}
i.e.\ on the rising branch of $\varrho$ just inside $r_\star$. If this set is empty, we use the coordinate midpoint of $r_{\rm in}$ and $r_\star$: 
\begin{equation*}
    r_o=\frac{(r_{\rm in}+r_\star)}2.
\end{equation*}
This happens only for $(a,Bm)=(0.6,0.6)$, where $\varrho(r_+)/\varrho_\star=0.9417$. For Figs.~\ref{fig:S2}--\ref{fig:S4} we instead fix $r_o'/m=100$.

A panel is admissible only if $r_{\rm in}<r_o<r_\star$ and $Q>0$, $\tilde g_{\phi\phi}>0$ at the observer, and $B<B_{\rm CTC}$, where $r_{\rm in}$ is $r_+$ for a black hole and the excised core for the horizonless case. Admissibility was checked for every panel shown (Table~\ref{tab:panels}).

The 5-class source dependence is quantified by $f_{\rm change}$, the solid-angle fraction of directions whose class changes between $r_L=r_\star$ and $r_L=\infty$. Let $c_{L}(\vartheta,\psi)\in\{$captured (direct), captured (bounce), sky (direct), sky (bounce), trapped$\}$ be the class of the backward ray with sources on $r=r_L$. We define
\begin{equation}
 f_{\rm change}=\frac{1}{4\pi}\int_{0}^{\pi}\int_{0}^{2\pi}
 \mathds{1}\left[c_{r_\star}(\vartheta,\psi)\neq c_{\infty}(\vartheta,\psi)\right]
 \sin\vartheta d\psi d\vartheta,
 \label{eq:f_change}
\end{equation}
where $c_\infty$ refers to the regular hypersurface $r=\infty$. For $a=0$ the integral \eqref{eq:f_change} is exact. Let $\vartheta$ be the angle between the ray and the inward radial direction, so $\cos\vartheta$ is uniform on $[-1,1]$. With $w_h=(1-m^2B^2)/2m$ define the legs (in $w$) $\mathcal L_{\rm in}=[w_o,w_h]$, $\mathcal L_\star=[0,w_o]$, $\mathcal L_\infty=[-mB^2,w_o]$ and
\begin{equation}
 M_j=\max_{w\in\mathcal L_j}f(w),\qquad \chi_j=\sqrt{1-f_o/M_j},
 \label{eq:two_legged_max}
\end{equation}
where $M_j$ is the maximum of the endpoint values and of $f(w_+)$ if $w_+\in\mathcal L_j$. A ray crosses leg $j$ iff $|\cos\vartheta|>\chi_j$. Hence $\mathcal C_d=\tfrac12(1-\chi_{\rm in})$, $\mathcal K_d=\tfrac12(1-\chi_L)$, $\mathcal C_b=\tfrac12[\chi_L-\chi_{\rm in}]_+$, $\mathcal K_b=\tfrac12[\chi_{\rm in}-\chi_L]_+$, $\mathcal T=\min(\chi_{\rm in},\chi_L)$ (Table \ref{tab:fractions}, with $\chi_{\rm in}=\cos\vartheta_{\rm in}$, $\chi_\star=\cos\vartheta_L$ for $r_L=r_\star$). Since $\mathcal L_\star\subset\mathcal L_\infty$, $\chi_\infty\ge\chi_\star$ and
\begin{equation}
 f_{\rm change}=\tfrac12\big(\chi_\infty-\chi_\star+[\chi_{\rm in}-\chi_\star]_+-[\chi_{\rm in}-\chi_\infty]_+\big).
\end{equation}
\subsection{Radial geodesic classification}
\begin{figure*}
    \includegraphics[width=0.80\textwidth]{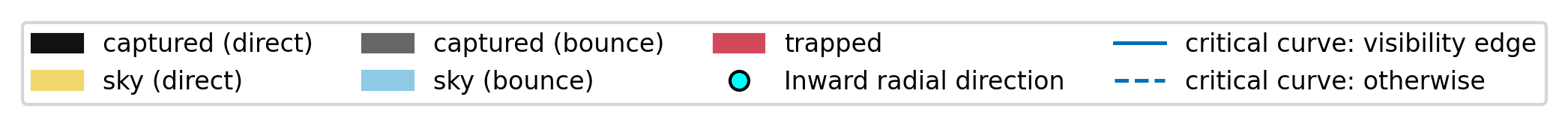}
    \caption{Labels for Figs. \ref{fig:S1a}--\ref{fig:S4}. ``Inward radial direction" is identified by $\vartheta=0$. Critical curve arcs that separate the visible from the dark regions are drawn solid, and the critical arcs whose two sides do not differ in visibility are drawn dashed. The maps are azimuthal equidistant projections of the observer's celestial sphere; equal areas on the disk are not equal solid angles.}
    \label{fig:Labels}
\end{figure*}
\begin{figure*}[t]
    \centering
    \subfloat[Regime I: $a/m=0.45$.]{
        \includegraphics[width=0.675\textwidth]{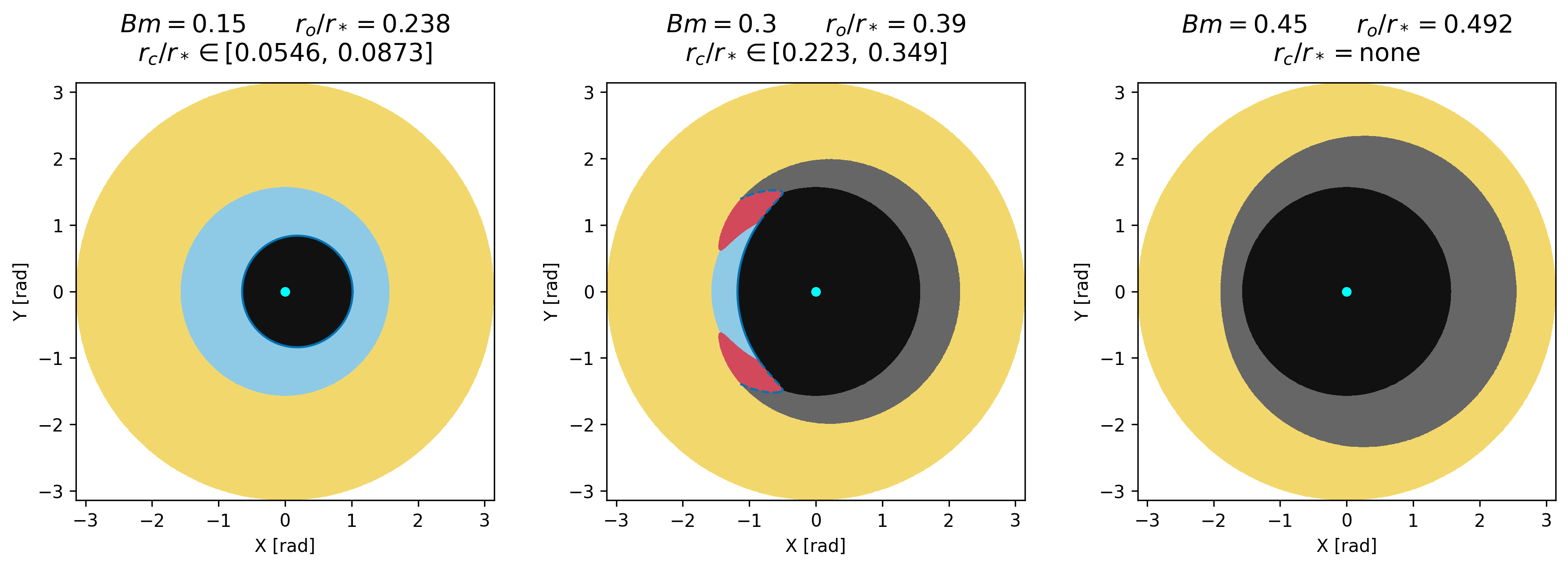}
        \label{fig:S1_a_0.45}
    }

    \vspace{0.3cm}

    \subfloat[Regime II: $a/m=0.6$.]{
        \includegraphics[width=0.675\textwidth]{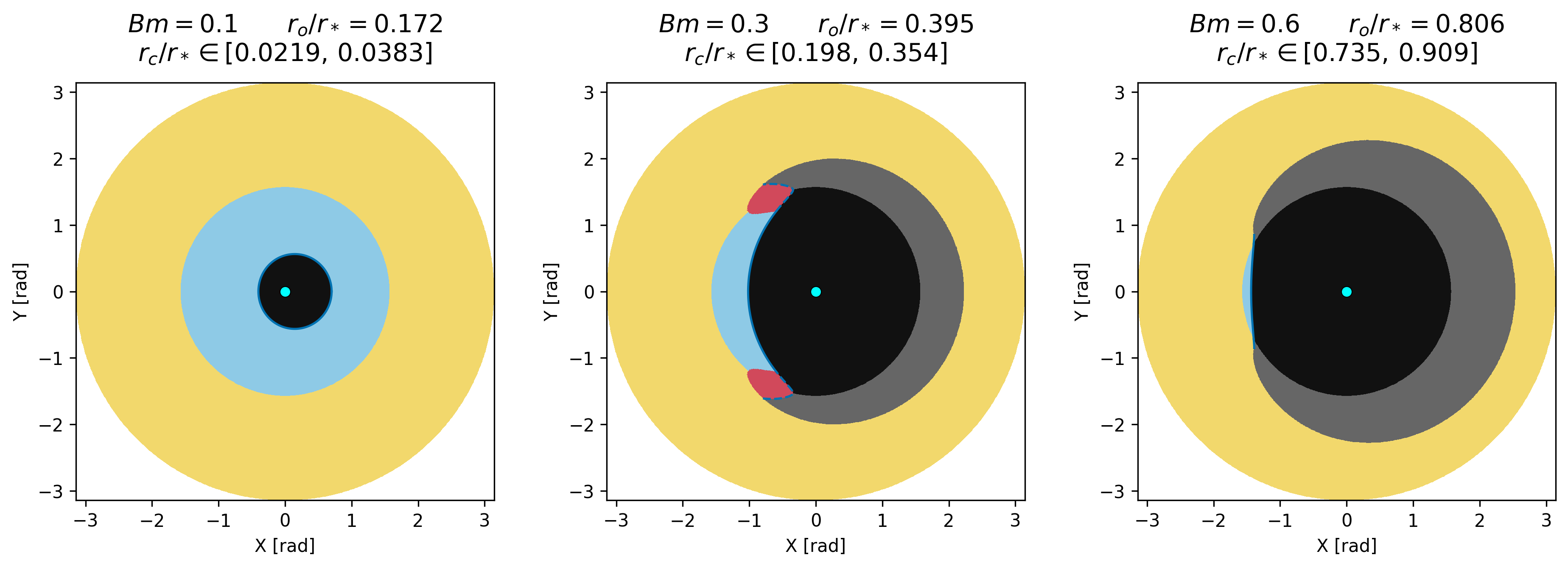}
        \label{fig:S1_a_0.6}
    }

    \caption{Full-sky classification of null-geodesic directions for regimes I--II for a finite-distance ZAMO at $(r_o/m,\theta_o)$, shown in an azimuthal equidistant projection. The observer is placed at  $r_o=r(\varrho_o=0.9\varrho_{\star})$ with $\theta_o=\pi/2$ for all panels except for the $(a/m=0.6,Bm=0.6)$ configuration where $\varrho(r_+)/\varrho_{\star}=0.9417$ at $r_+=1.1603$, so $\varrho$ already exceeds $0.9\varrho_{\star}$ at the horizon. So, we choose $r_o$ at the coordinate midpoint between $r_{\rm in}$ and $r_L$ with $\theta_o=\pi/2$. Labels: Fig. \ref{fig:Labels}}
    \label{fig:S1a}
\end{figure*}
\begin{figure*}[t]
    \centering
    \subfloat[Regime III: $a/m=0.98$.]{
        \includegraphics[width=0.675\textwidth]{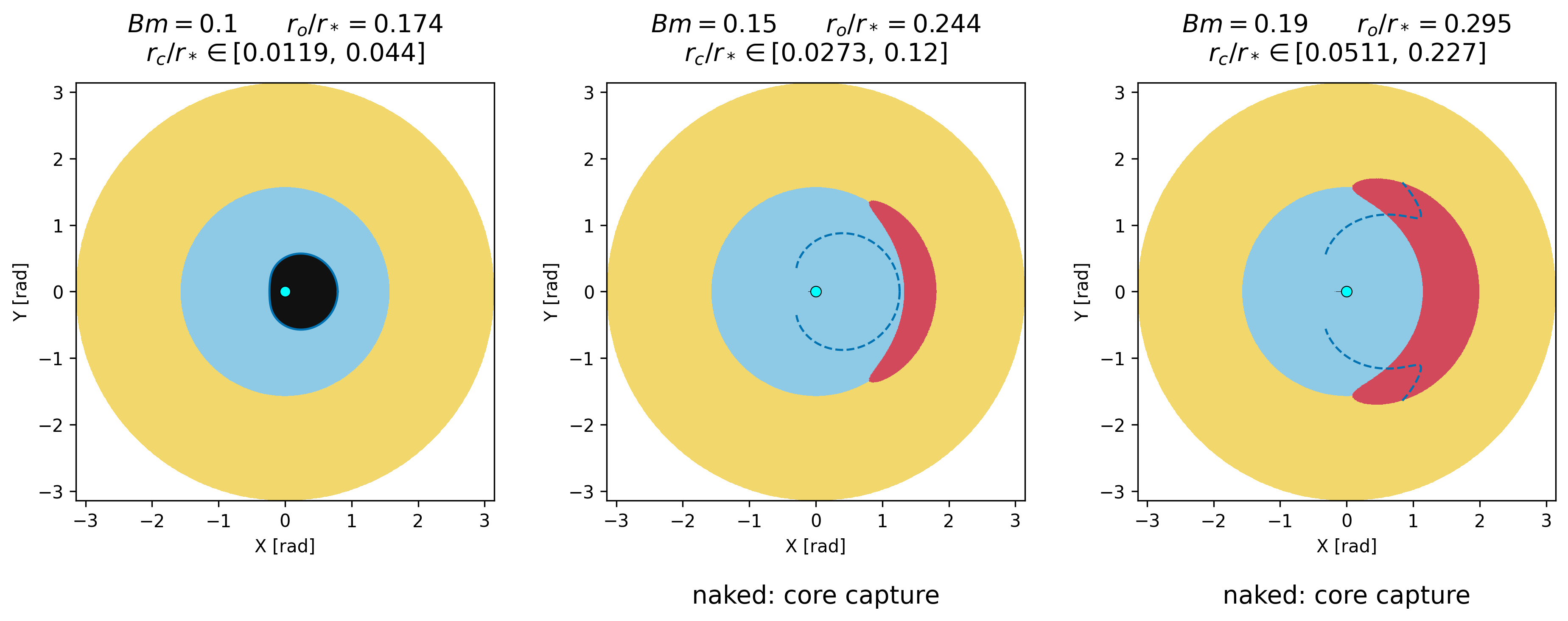}
        \label{fig:S1_a_0.98}
    }

    \vspace{0.3cm}

    \subfloat[Regime IV: $a/m=1.0$.]{
        \includegraphics[width=0.675\textwidth]{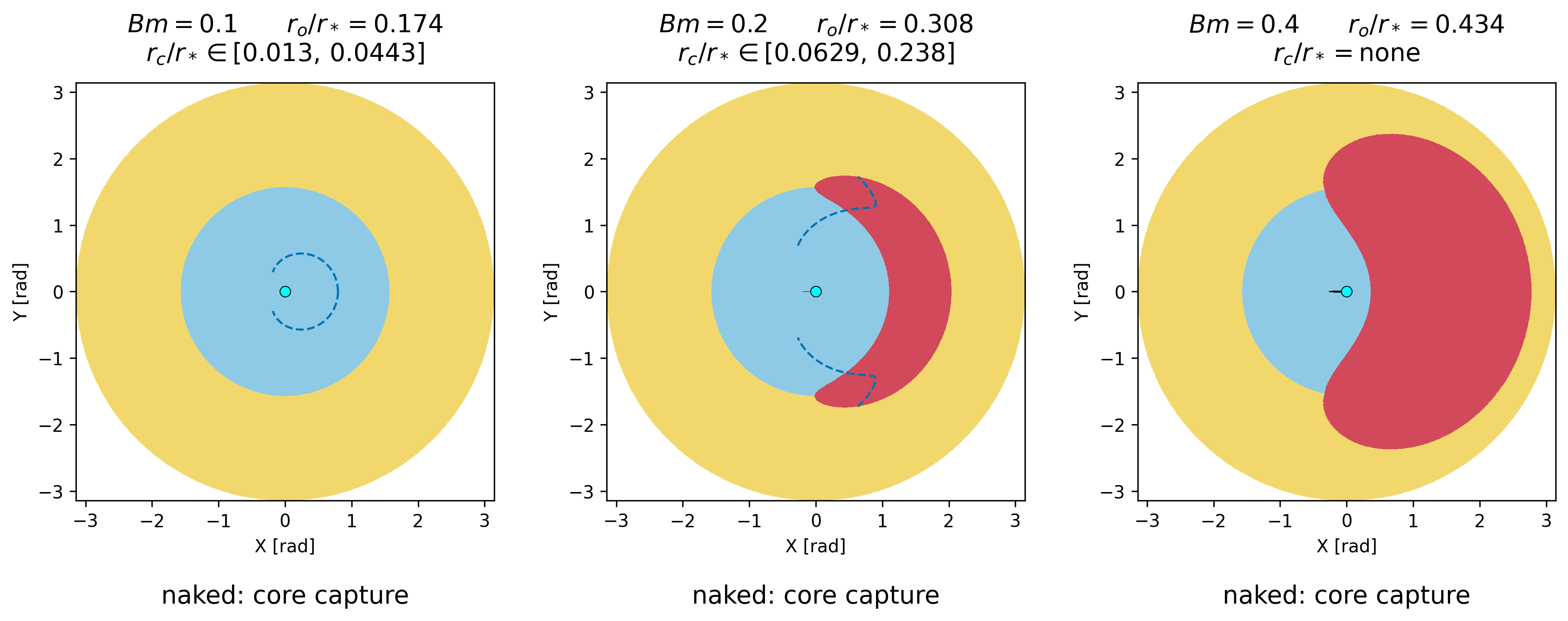}
        \label{fig:S1_a_1.0}
    }

    \caption{Full-sky classification of null-geodesic directions for regimes III--IV for a finite-distance ZAMO at $(r_o/m,\theta_o)$, shown in an azimuthal equidistant projection. The observer is placed at  $r_o=r(\varrho_o=0.9\varrho_{\star})$ with $\theta_o=\pi/2$ for all panels. Labels: Fig. \ref{fig:Labels}}
    \label{fig:S1b}
\end{figure*}
\begin{figure*}[htbp]
    \centering
    \includegraphics[width=0.675\textwidth]{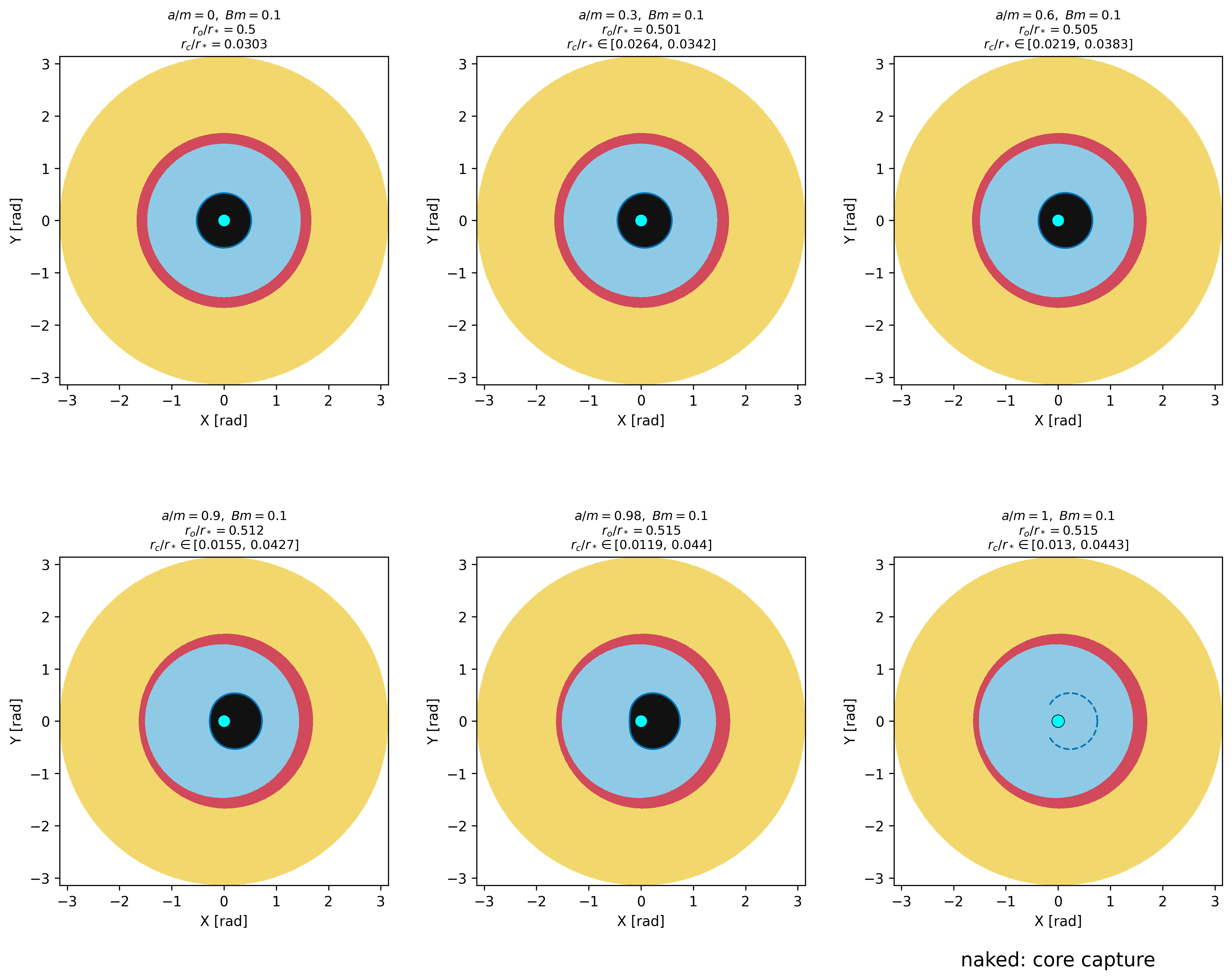}
    \caption{The variation of sky maps as the magnetic-field strength is fixed at $Bm=0.1$ and the spin parameter $a/m$ varies. The observer is placed at a fixed reduced radial coordinate $r_o'/m=100$, with $\theta_o=\pi/2$. The corresponding physical observer position  (Sec. \ref{sec:Obs_src_placement}) lies at approximately $r_o/r_\star\simeq 0.5$ for all configurations shown. The horizon disappears for $a>a_e=m/(1+m^2B^2)=0.9901m$ and hence, we don't see a captured region in the last panel for $Bm=0.1$. Labels: Fig. \ref{fig:Labels}}
    \label{fig:S2}
\end{figure*}
\begin{figure*}[htbp]
    \centering
    \includegraphics[width=0.90\textwidth]{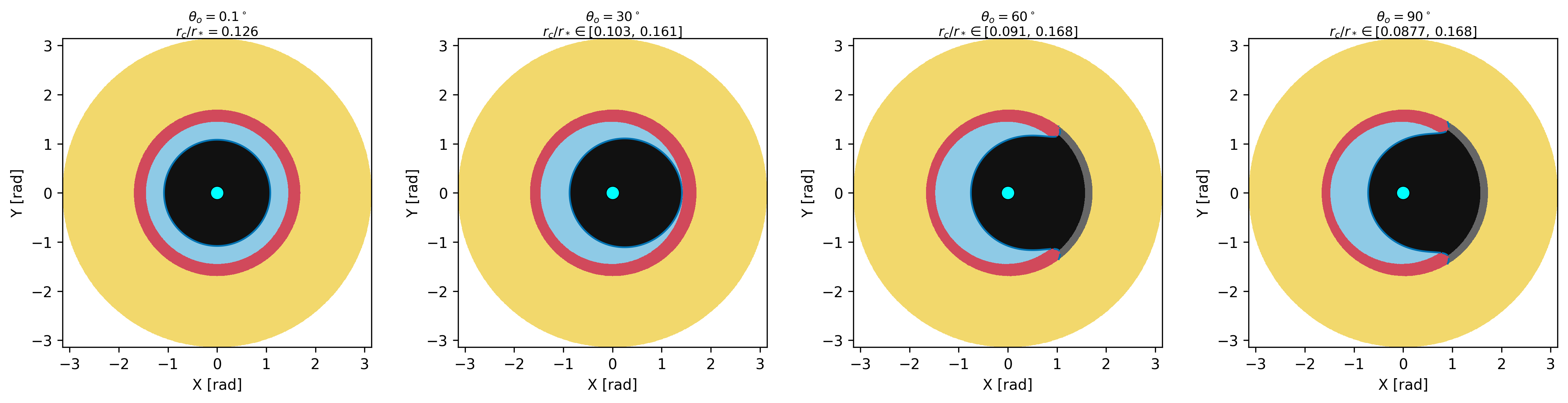}
    \caption{The variation of sky maps as the spin and magnetic-field parameters are fixed at $a/m=0.6$ and $Bm=0.2$, respectively, while the observer inclination $\theta_o$ varies. The observer is placed at a fixed reduced radial coordinate $r_o'/m=100$ (Sec. \ref{sec:Obs_src_placement}) with the corresponding physical radial position $r_o/r_\star\simeq 0.84$. Labels: Fig. \ref{fig:Labels}}
    \label{fig:S3}
\end{figure*}
\begin{figure*}[htbp]
    \centering
    \includegraphics[width=0.90\textwidth]{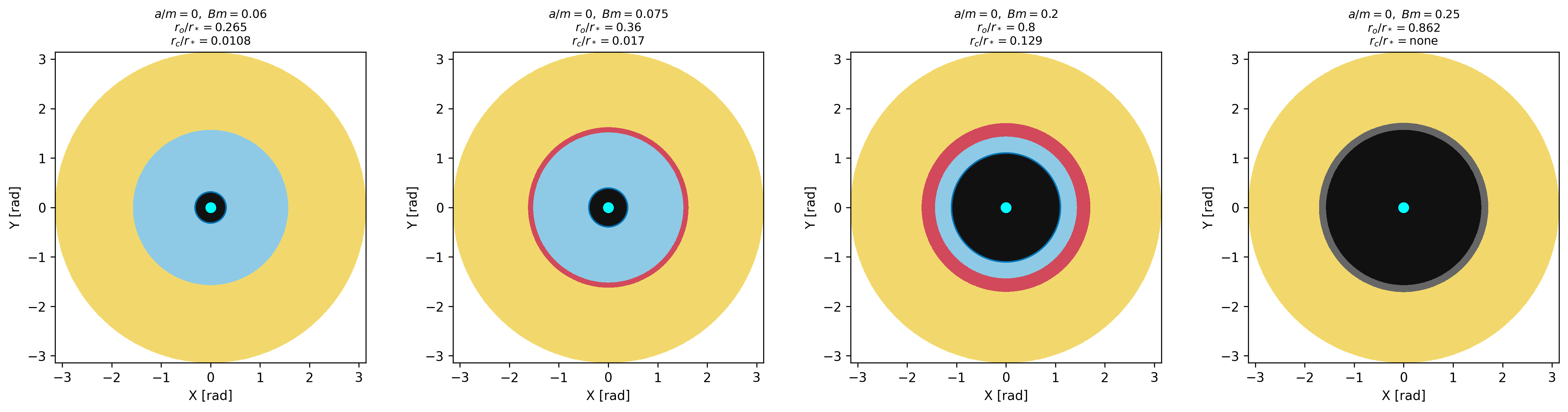}
    \caption{Onset of the trapped rays for the static ($a=0$) case as the magnetic-field strength is increased. The observer is placed at a fixed reduced radial coordinate $r_o'/m=100$ with $\theta_o=\pi/2$. $B_{\rm l}m=0.0698$ and $B_{\rm u}m\simeq0.2404$ define the range where the trapped regions exist for $r_o'/m=100$. Since $Bm=0.06$ and $Bm=0.25$ lie outside this range, we don't see any trapped rays in the first and last panel. Labels: Fig. \ref{fig:Labels}}
    \label{fig:S4}
\end{figure*}
Each direction on the observer's celestial sphere determines a pair $(\ell,\kappa)$ and hence a radial potential. In terms of the normalized constants,
\begin{equation}
\frac{\mathcal R(r)}{E^2}
=(r^2+a^2-a\ell)^2-\kappa Q(r).
\label{eq:R_2}
\end{equation}
We locate the real roots of this potential and denote the nearest roots below and above the observer's radial coordinate by $r_{\rm lo}$ and $r_{\rm hi}$, respectively. When both exist,
\begin{equation}
r_{\rm lo}<r_o<r_{\rm hi}.
\end{equation}
Together with the initial radial direction of the backward ray, this root structure yields the possible radial outcomes summarized in Table~\ref{tab:radial_outcomes}.
\begin{table*}[ht]
    \centering
    \begin{tabular}{c c l l}
        \hline
        $r_{\rm lo}\in(r_{\rm in},r_o)$& $r_{\rm hi}\in(r_o,r_L)$&
        Inward backward ray & Outward backward ray\\
        \hline
        none & none &
        Captured (direct)&
        Sky (direct)\\
        none & finite &
        Captured (direct)&
        Captured (bounce)\\
        finite & none &
        Sky (bounce)&
        Sky (direct)\\
        finite & finite &
        Trapped&
        Trapped\\
        \hline
    \end{tabular}
    \caption{Radial outcomes determined by the turning points $(r_{\rm in}<r)$ nearest to the observer. Only simple roots where $R$ changes sign count. The inner boundary $r_{\rm in}$ is $r_+$, or the excised core for $B>B_{\rm ext}$. ``None" means no simple root in the stated interval. A root with $r_{\rm hi}\ge r_L$ counts as none. Directions approaching a double root (or a higher-order root) of $\hat{\mathcal R}$ take infinite affine parameter; they form a set of measure zero and belong to no class.} 
    \label{tab:radial_outcomes}
\end{table*}
The sky maps in Figs.~\ref{fig:S1a}--\ref{fig:S1b} show the resulting classification for several values of the spin parameter. The shadow includes both rays that proceed directly towards the horizon and initially outward-directed rays that encounter a radial turning point before being redirected towards the black hole. Conversely, initially inward-directed rays can turn around and reach the source sphere. An outward-directed ray with no further radial turning point proceeds towards increasing $r$ and reaches the source sphere at finite $r_L$. Both these categories are classified as reaching the ``sky". Thus, the shadow and the other regions of the sky cannot in general be identified from the initial radial direction alone.

Directions whose backward ray has radial turning points $r_{\rm in}<r_{\rm lo}<r_o<r_{\rm hi}<r_L$ are called \emph{trapped}. Such rays reach neither the horizon (or the excised core) nor the source sphere, so no flux from either arrives along them. In an image with sources only on $r_L$ they are dark, but unlike the shadow they are not captured \cite{PerlickTsupko2022}; we therefore plot them separately (red). We distinguish three dark sets: $\mathcal S_H$ (rays absorbed at the horizon, $B\le B_{\rm ext}$), $\mathcal S_{\rm core}$ (rays absorbed at the excised core, $B>B_{\rm ext}$) and $\mathcal T$. Only one of $\mathcal S_H,\mathcal S_{\rm core}$ is nonempty for a given panel. Their extent depends strongly on the magnetic-field strength and spin.

For $a=0$ and an observer outside the inner photon sphere ($r_c<r_o$), the classes follow from
the turning-point structure of $1-\kappa f$, with
\begin{equation}
\sin^2\vartheta_{\rm in}=\frac{f_o}{f_c},\quad
\sin^2\vartheta_L=\frac{f_o}{f_L},\quad
\sin^2\vartheta_t=\frac{f_o}{\min(f_c,f_L)},
\end{equation}
where $f_o=f(r_o)$, $f_c=f(r_c)$ is the local maximum of $f$ (inner photon sphere) and $f_L=f(r_L)$ is the value at the source sphere. Here $\vartheta$ is the angle between the ray direction and the radial direction at the observer, and $f_o<\min(f_c,f_L)$ is assumed. $\vartheta=0$ points directly towards the center of the black hole marked by the cyan dot in Figs. \ref{fig:S1a}--\ref{fig:S4}. The sky fractions are collected in Table~\ref{tab:fractions}. Directly captured rays are those with $\kappa< 1/f_c$ pointing inward, so their fraction $\tfrac12(1-\cos\vartheta_{\rm in})$ is independent of $r_L$. The shadow is the direct plus bounce-captured fractions; it coincides with the direct-capture fraction when $f_L<f_c$.

\begin{table}[h]
\centering
\begin{tabular}{lcc}
\hline
Class & $f_L<f_c$ & $f_c<f_L$\\
\hline
captured (direct)  & $\tfrac12(1-\cos\vartheta_{\rm in})$ & $\tfrac12(1-\cos\vartheta_{\rm in})$ \\
captured (bounce)  & $0$ & $\tfrac12(\cos\vartheta_L-\cos\vartheta_{\rm in})$ \\
sky (direct)       & $\tfrac12(1-\cos\vartheta_t)$ & $\tfrac12(1-\cos\vartheta_L)$ \\
sky (bounce)       & $\tfrac12(\cos\vartheta_{\rm in}-\cos\vartheta_t)$ & $0$ \\
trapped            & $\cos\vartheta_t$ & $\cos\vartheta_{\rm in}$ \\
\hline
\end{tabular}
\caption{Fractions of the observer's sky ($a=0$, $r_o>r_c$). In both columns the fractions
sum to one, and $\vartheta_t=\vartheta_{\rm in}$ when $f_L>f_c$. $\vartheta$ is obtained from the black hole direction.}
\label{tab:fractions}
\end{table}
\subsection{Critical curve and shadow edge}
\label{sec:edge}
Traditionally, the shadow edge is identified with the critical curve, i.e.\ the set of directions whose backward rays asymptotically approach unstable spherical photon orbits \cite{Synge1966,Grenzebach2014,PerlickTsupko2022}. In the Kerr-BR$_0$ spacetime this identification fails in general. The radial classification of Table~\ref{tab:radial_outcomes} contains five classes, and the screen $r=r_L$ and the inner boundary (horizon or excised core) both terminate rays. We therefore define the shadow edge independently of spherical photon orbits and compare it with the critical curve.

We fix the sources on $r=r_L$ and trace rays backwards from the observer. A direction $\boldsymbol n$ is illuminated if its backward ray reaches $r_L$, with first contact counted as a hit. The visible set is
\begin{align}
  \mathcal V=\mathcal K_{\rm d}\cup\mathcal K_{\rm b},
\end{align}
the union of the direct and bounce sky classes. The dark set is
\begin{align}
  \mathcal D=\mathcal C_{\rm d}\cup\mathcal C_{\rm b}\cup\mathcal T,
\end{align}
the union of the direct and bounce capture and trapped rays. The \emph{visible edge} is
\begin{align}
  \mathcal E_{\rm vis}
  =\overline{\mathcal V}\cap\overline{\mathcal D},
\end{align}
where the closures are taken on the observer's sky. This definition includes limiting directions that may belong to neither of the regular classes themselves. The \emph{critical curve} $\mathcal C_{\rm crit}$ is the set of directions whose backward rays approach a double root of $\hat {\mathcal R}$ with $\hat {\mathcal R}''>0$ asymptotically, with $(\ell,\kappa)$ given by Eqs.~\eqref{eq:Spherical_L}--\eqref{eq:Spherical_K}. In general, $\mathcal C_{\rm crit}\not\subset\mathcal E_{\rm vis}$ and $\mathcal E_{\rm vis}\not\subset\mathcal C_{\rm crit}$. We can also define
\begin{align}
\mathcal S =
\mathcal{C}_{\rm d} \cup \mathcal{C}_{\rm b}.
\end{align}
$\mathcal S_H$ now denotes horizon capture (the usual shadow) and $\mathcal S_{\rm core}$ denotes capture by the excised core.

Approach to a double root takes infinite affine parameter, so critical rays themselves are neither captured nor reaching $r_L$ and have zero measure. For a simple tangency at $r_L$ (a simple root of $\hat R$ with $\hat R(r_L)=0$) we count first contact as a hit; there $\ddot r=(E^2\Omega^4/2\rho^4)\hat {\mathcal R}'$ and the ray turns at the screen.

An edge point arises in one of three ways:
\begin{enumerate}
  \item[(i)] A critical ray with $r_+<r_c<r_o$ can separate direct capture from the sky (the standard inward-approaching case).
    \item[(ii)] A critical ray with $r_o<r_c<r_L$ can separate visible from dark directions. Such a ray is initially directed outward, turns, and subsequently approaches the unstable spherical orbit. A cut $r_c<r_o$ would miss this arc;
  \item[(iii)] A simple grazing contact with the source screen, $\widehat{\mathcal R}(r_L)=0$, can separate directions reaching the screen from those captured after a radial turn, or from trapped directions.
    \item[(iv)] In the horizonless case, grazing contact with the absorbing core can separate core-captured directions from those that turn outside the core and reach the screen.
\end{enumerate}
In terms of the resulting ray classes, case (i) separates direct capture from the sky, whereas cases (ii) and (iii) separate sky-reaching directions from dark directions. Depending on $\mathcal R(\ell,\kappa)$, the dark directions may correspond to bounce capture or to trapped trajectories. Conversely, a critical ray need not lie on $\mathcal E_{\rm vis}$: it may be illuminated on both side. The limiting case $r_c=r_o$ is included by continuity.
\paragraph*{Examples (Fig.~\ref{fig:S1a}--~\ref{fig:S1b}).}
\begin{itemize}
  \item \emph{Critical ray inside the dark region}, $(a,Bm)=(0.45,0.30)$, Fig. \ref{fig:S1_a_0.45}: the inward critical ray at $n^{(\phi)}=0.47$ approaches $r_c\simeq3.0006$. Direct capture and trapping meet there, so both sides are dark and the arc is not part of $\mathcal E_{\rm vis}$.
  \item \emph{Screen-defined edge}, $(0.45,0.45)$, Fig. \ref{fig:S1_a_0.45}: no spherical orbit exists in the exterior, yet the edge is sharp. At $n^{(\phi)}=0$ an outward ray grazes $r_L$ and separates the direct sky from capture after a turn. The total captured fraction is $\simeq0.8175$ (direct $0.5$ plus bounce $0.3175$), whereas the direct fraction alone gives $0.5$.
  \item \emph{Outward critical ray on the edge}, $(0.6,0.6)$, Fig. \ref{fig:S1_a_0.6}: for $n^{(\phi)}=0.87$ one has $r_o=1.529<r_c=1.577<r_\star=1.897$. The outward ray approaches an unstable orbit and the arc bounds the thin visible sliver. It is absent if only $r_c<r_o$ is retained.
  \item \emph{Critical curve with a negligible dark region},  $(1.0,0.1)$,  Fig. \ref{fig:S1_a_1.0}: captured fraction $\sim4.83\times10^{-6}$. The arcs lie entirely inside $\mathcal V$ and bound nothing.
\end{itemize}
In the figures, critical curves are drawn solid if they lie on the border between dark and bright regions, otherwise, they are marked by dashes.

The edge depends on the screen $r_L$ through $\mathcal K_{\rm b}$ and $\mathcal C_{\rm b}$. This is the origin of $f_{\rm change}$ Eq. \eqref{eq:f_change}: for example, the classification of $\sim9$--$20\%$ of the sky changes between $r_L=r_\star$ and $r_L=\infty$ for $Bm\gtrsim0.15$ for Figs. \ref{fig:S1a}--\ref{fig:S1b}. It must be noted that $f_{\rm change}$ is an observer-dependent quantity that varies strongly with the observer placement. The critical curve is independent of $r_L$ (it depends only on $r_c$ and $r_o$), so its relation to $\mathcal E_{\rm vis}$ changes with the screen.
\subsection{Static case: onset of trapped rays.}
As in Sec. \ref{sec:static}, for $a=0$, we write the radial potential as 
\begin{equation}
\frac{\hat R}{r^4}=1-\kappa f(w),\qquad w=\frac1r-mB^2,    
\end{equation}
with
\begin{equation}
    f(w)=(w^2+B^2)(1-m^2B^2-2mw).
\end{equation}
We set $m=1$ below. Note $w=1/r'$ with $r'$ the radial coordinate of the original Schwarzschild--BR form. Writing $h=1/\kappa$, turning points satisfy $f(w)=h$, and the observer's sky condition is $h>f(w_o)$. The extrema of $f$ obey $3w^2-(1-B^2)w+B^2=0$; they are outside the horizon iff $B\le B_d$ (Eq. \eqref{eq:B_d}). The larger root $w_+$ is the maximum $f_c=f(w_+)$ (unstable inner photon sphere) and the smaller one is the minimum (stable outer photon sphere), around which trapped rays oscillate (see Sec. \ref{sec:static}). Trapped rays need turning points on both sides of the observer, i.e. $0\le w_{L}<w_o<w_{+}$ and
\begin{equation}
    f(w_o)<h<\min(M_{\rm in}, M_L),
\end{equation}
where $M$ is the two-legged maximum from \eqref{eq:two_legged_max}. For $r_L'\to\infty$ (i.e.\ $r_L\to r_\star$) $f_L\to f(0)=B^2(1-B^2)$, which is the maximal case treated below.

Since $f(w)-f(0)=-w\,[\,2w^2-(1-B^2)w+2B^2\,]$ has a double root at $w_+$ when $(1-B^2)^2=16B^2$, solving $f(w_+)=f(0)$ gives $Bm\equiv B_tm=\sqrt5-2$.
\subsubsection{$B\le B_t$}
Here $f(0)\le f(w_+)$ and the condition reduces to $f(w_o)<f(0)$, i.e.\ $r_t'<r_o'$ with
\begin{equation}
r_t'=\frac1{w_t},\qquad
w_t=\frac14\Big[(1-B^2)-\sqrt{(1-B^2)^2-16B^2}\Big].
\label{eq:r_t}
\end{equation}
$r_t'$ is real iff $Bm\le\sqrt5-2$. At equality $w_t=w_+$, so $r_t'=r_c'$ and every observer outside the photon sphere has trapped directions; the criterion continues smoothly into the next regime. We get a trapped region iff $w_o<w_+$ and $f(w_o)<\min(f(w_+),f_L)$.

\subsubsection{$B_t<B<B_d$}
Now $f(w_+)<f(0)$ and the condition is $f(w_o)<f(w_+)$. Because $w_+$ is a double root of $f(w)-f(w_+)$,
\begin{equation}
f(w)-f(w_+)=-2\,(w-w_+)^2(w-w_u),
\end{equation}
where
\begin{equation}
    w_u=\frac{1-B^2}{2}-2w_+=\frac16\Big[(1-B^2)-2\sqrt{(1-B^2)^2-12B^2}\Big],
\end{equation}
so $f(w_o)<f(w_+)\iff w_o>w_u\iff r_o'<r_u'\equiv1/w_u$. One has $w_u>0$ iff $Bm>\sqrt5-2$ ($r_u'\to\infty$ there), and $r_u'\to r_c'$ as $Bm\to2-\sqrt3$. Trapped directions therefore exist for $r_c'<r_o'<r_u'$, whereas $r_t'<r_o'$ characterizes only the first regime.

\paragraph{Range in $B$ for fixed observer.} For fixed $w_o$, trapping exists only for $B_{\rm l}<B<B_{\rm u}$, where
$f(w_o)=f(0)$ and $f(w_o)=f(w_+)$ give
    \begin{align}
B_{\rm l} m&=\sqrt{\frac{m w_o(1-2m w_o)}{2+m w_o}}
\label{eq:B_l}
\end{align}
\begin{equation}
\begin{aligned}
&B_{\rm u}m ={}\\
&\begin{cases}
    \sqrt{9+2mw_o-4\sqrt{(mw_o)^2+2mw_o+5}},
    & 0<w_o\leq w_d,\\
    \sqrt{\frac{mw_o(1-3mw_o)}{1+mw_o}},
    & w_d<w_o<B_t.
\end{cases}
\end{aligned}
\label{eq:B_u}
\end{equation}
where $w_d=(1-B_d^2)/6\simeq0.154701$.

$B_{\rm l}$ lies in the first regime and $B_{\rm u}$ in the second ($B_{\rm u}>\sqrt5-2$ for any finite $r_o'$). For $r_o'=100m$: $B_{\rm l}m\simeq0.0698$ and $B_{\rm u}m\simeq0.2404$. This is shown in Fig.~\ref{fig:S4}; no trapping exists outside $(B_{\rm l},B_{\rm u})$. Trapped rays oscillate about the radially stable outer photon sphere and exist only if it does ($Bm<2-\sqrt3$).
\subsection{Results}
\paragraph{Figures.} Figs.~\ref{fig:S1a}--\ref{fig:S1b} (one row per spin regime I--IV, Table~\ref{tab:spin_regimes}) shows the maps for $B$ values spanning the topology changes of Table~\ref{tab:spin_regimes}; Fig.~\ref{fig:S2} varies $a$ at fixed $Bm=0.1$; Fig.~\ref{fig:S3} varies $\theta_o$ at $a/m=0.6$, $Bm=0.2$; Fig.~\ref{fig:S4} shows the onset of trapping at $a=0$.
\paragraph{Static benchmark.} For $a=0$ and $m=1$ a backward ray is trapped iff $w_o<w_+$ and $f(w_o)<h<F$, $F\equiv\min(f(w_+),f_L)$, with $h=f(w_o)/\sin^2\vartheta$; the trapped directions form the band $\sin^2\vartheta>f(w_o)/F$, i.e.\ a fraction $\sqrt{1-f(w_o)/F}$ of the sky. 
\paragraph{Spin and inclination.} At $Bm=0.1$, $r'_o=100m$, captured (direct) fraction decreases slowly with spin from $0.0667$ for $a=0$ to $0.0642$ for $a/m=0.98$ while the trapped fraction stays within $0.0984$--$0.1020$; at $a=m$ the horizon is absent and the captured fraction collapses to $4.28\times10^{-6}$ which is the core capture corresponding to our modeling choice of excising the $r<r_x$ region (Sec. \ref{sec:critical_values}). The changing skymaps with spin are shown in Fig. \ref{fig:S2}. At $a/m=0.6$, $Bm=0.2$, captured (direct) rises from $0.265$ ($\theta_o=0.1^\circ$) to $0.303$ ($\theta_o\ge60^\circ$);  captured (bounce) is absent at $0.1^\circ$ and $30^\circ$ and present at $60^\circ$ and $90^\circ$, and the trapped fraction falls from $0.123$ to $0.076$. Skymaps for a changing observer inclination are shown in Fig. \ref{fig:S3}.
\paragraph{Regimes.} For $B_2<B<\min(B_3,B_{\rm CTC})$ with no photon region the direct capture fraction is the full inward hemisphere $0.5000 $ at $a/m=0.45$, $Bm=0.45$. However, the bounced capture rays also contribute to the shadow, so, the shadow fraction $>0.5$. For naked singularities there is no horizon-bounded shadow; the dark set is $\mathcal S_{\rm core}\cup\mathcal T$. For $(a,Bm)=(1,0.4)$ the trapped fraction is $0.45985$ and the core-absorbed fraction $5.08\times10^{-4}$ (total $0.46036$).
\paragraph{$f_{\rm change}$.} For the Figs. \ref{fig:S1a}--~\ref{fig:S1b} panels in Table \ref{tab:panels}, $f_{\rm change}\approx0.09-0.2$, except for $Bm=0.10$ where it is $<10^{-4}$ (for the $\varrho_o=0.9\varrho_\star$ placement). Thus, for $Bm>0.10$, the classification of $9\%-20\%$ of the rays depends on the choice of source sphere $r_L=r_\star$ vs. $\infty$. For Fig. \ref{fig:S2}, we see in Table \ref{tab:panels} that changing the spin parameter for a constant $B$, $f_{\rm change}$ is almost constant, however it decreases with increasing inclination of the observer as shown by Fig. \ref{fig:S3}. For the static case, $f_{\rm change}$ shows a non-monotonic behavior (Fig. \ref{fig:S4}).
\begin{table*}[t]
    \centering
    \small
    \setlength{\tabcolsep}{5pt}
    \renewcommand{\arraystretch}{1.15}
    \caption{Observer parameters of the panels in Figs.~\ref{fig:S1a}--\ref{fig:S4} including the proper radial distances from the inner boundary to the observer, $d_{\rm in \to o}$ and from the observer to the source, $d_{o\to L}$, and the fractional change $f_{\rm change}$. For Figs. \ref{fig:S1a}--\ref{fig:S1b}, the observer is placed at  $r_o=r(\varrho_o=0.9\varrho_{\star})$ for all panels except for the $(a/m=0.6,Bm=0.6)$ configuration where $r(0.9\varrho_{\star)}<r_+$. So, we choose $r_o$ at the coordinate midpoint between $r_{\rm in}$ and $r_L$. For Figs.~\ref{fig:S2}--\ref{fig:S4}, the  observer is placed at $r_o'/m=100$.}
    \label{tab:panels}

    \begin{tabular}{c c c c c c c c c c c}
        \hline
        Figure & $a/m$ & $Bm$ & $r_{\rm in}$ & $r_o$ & $\theta_o$
        & $r_\star$ & $\varrho_o/\varrho_{\star}$
        & $d_{\rm in\to o}$ & $d_{o\to L}$ & $f_{\rm change}$ \\
        \hline

        \multirow{6}{*}{Fig.~\ref{fig:S1a}}
        & \multirow{3}{*}{$0.45$}
        & $0.15$ & $1.846$ & $10.44$ & $90^\circ$ & $43.84$ & $0.900$ & $8.75$ & $3.17$ & $0.1218$\\
        & & $0.30$ & $1.717$ & $4.10$ & $90^\circ$ & $10.52$ & $0.900$ & $3.97$ & $1.75$ & $0.1588$\\
        & & $0.45$ & $1.531$ & $2.15$ & $90^\circ$ & $4.37$ & $0.900$ & $1.90$ & $1.44$ & $0.0987$\\
        \cline{2-11}

        & \multirow{3}{*}{$0.60$}
        & $0.10$ & $1.778$ & $17.04$ & $90^\circ$ & $98.93$ & $0.900$ & $13.12$ & $4.66$ & $<10^{-4}$ \\
        & & $0.30$ & $1.611$ & $3.98$ & $90^\circ$ & $10.08$ & $0.900$ & $4.08$ & $1.78$ & $0.1828$\\
        & & $0.60$ & $1.160$ & $1.529$ & $90^\circ$ & $1.897$ & $0.988$ & $1.53$ & $0.52$ & $0.1985$\\
        \cline{2-11}
        \multirow{6}{*}{Fig.~\ref{fig:S1b}}& \multirow{3}{*}{$0.98$}
        & $0.10$ & $1.131$ & $16.92$ & $90^\circ$ & $97.16$ & $0.900$ & $14.85$ & $4.67$ & $<10^{-4}$ \\
        & & $0.15$ & $0.0105$ & $10.18$ & $90^\circ$ & $41.65$ & $0.900$ & $13.78$ & $3.20$ & $0.0948$\\
        & & $0.19$ & $0.0166$ & $7.37$ & $90^\circ$ & $24.95$ & $0.900$ & $9.83$ & $2.61$ & $0.1245$\\
        \cline{2-11}

        & \multirow{3}{*}{$1.00$}
        & $0.10$ & $0.0049$ & $16.91$ & $90^\circ$ & $97.04$ & $0.900$ & $16.49$ & $4.67$ & $<10^{-4}$ \\
        & & $0.20$ & $0.0191$ & $6.82$ & $90^\circ$ & $22.16$ & $0.900$ & $8.49$ & $2.50$ & $0.1300$\\
        & & $0.40$ & $0.0674$ & $1.66$ & $90^\circ$ & $3.83$ & $0.900$ & $2.22$ & $2.01$ & $0.1215$\\

        \hline

        \multirow{6}{*}{Fig.~\ref{fig:S2}}
        & $0.00$ & $0.10$ & $1.9802$ & $50$ & $90^\circ$ & $100.00$ & $0.9950$& $16.517$ & $1.007$ & $0.0970$\\
        & $0.30$ & $0.10$ & $1.9337$ & $50$ & $90^\circ$ & $99.730$ & $0.9951$& $16.573$ & $1.004$ & $0.0974$\\
        & $0.60$ & $0.10$ & $1.7777$ & $50$ & $90^\circ$ & $98.925$ & $0.9952$& $16.777$ & $0.996$ & $0.0987$\\
        & $0.90$ & $0.10$ & $1.4028$ & $50$ & $90^\circ$ & $97.596$ & $0.9953$& $17.462$ & $0.982$ & $0.1009$\\
        & $0.98$ & $0.10$ & $1.1312$ & $50$ & $90^\circ$ & $97.156$ & $0.9954$& $18.544$ & $0.977$ & $0.1017$\\
        & $1.00$ & $0.10$ & $0.0049$ & $50$ & $90^\circ$ & $97.040$ & $0.9954$& $20.185$ & $0.976$ & $0.1019$\\

        \hline

        \multirow{4}{*}{Fig.~\ref{fig:S3}}& \multirow{4}{*}{$0.60$}& $0.20$ & $1.7129$ & $20$ & $0.1^\circ$& $23.941$ & $0.9992$& $8.841$ & $0.211$ & $0.2371$\\
        & & $0.20$ & $1.7129$ & $20$ & $30^\circ$& $23.941$ & $0.9992$& $8.841$ & $0.211$ &$0.2122$\\
        & & $0.20$ & $1.7129$ & $20$ & $60^\circ$& $23.941$ & $0.9992$& $8.841$ & $0.211$ &$0.1934$\\
        & & $0.20$ & $1.7129$ & $20$ & $90^\circ$& $23.941$ & $0.9992$& $8.841$ & $0.211$ &$0.1907$\\

        \hline

        \multirow{4}{*}{Fig.~\ref{fig:S4}}
        & \multirow{4}{*}{$0.00$}
        & $0.06$ & $1.9928$ & $73.529$ & $90^\circ$ & $277.778$ & $0.9864$& $25.811$ & $2.771$ & $0.0605$\\
        & & $0.075$ & $1.9888$ & $64$ & $90^\circ$ & $177.778$ & $0.9912$& $21.314$ & $1.781$ & $0.0873$\\
        & & $0.20$ & $1.9231$ & $20$ & $90^\circ$ & $25.000$ & $0.9988$& $8.532$ & $0.256$ & $0.2232$\\
        & & $0.25$ & $1.8824$ & $13.793$ & $90^\circ$ & $16.000$ & $0.9992$& $6.738$ & $0.166$ & $0.1453$\\

        \hline
    \end{tabular}
\end{table*}

\section{CONCLUSIONS}
\label{sec:conclusions}
We examine the strong gravitational features of the neutral Kerr–BR$_0$ spacetime and extend the previous studies on photon regions and black hole shadow. We impose an upper bound on the magnetic field parameter $B<B_{\rm CTC}$ to avoid the occurrence of closed timelike curves in the region under consideration. We identify up to two distinct spherical photon regions in the outer domain: an inner, radially unstable region that smoothly deforms from the Kerr photon region, and an outer, radially stable region. As $B$ varies, the two regions merge and, for $a<a_*\simeq0.548\,m$, there is a field interval with no spherical photon orbit outside the horizon. In the horizonless domain the radially unstable orbits can disappear altogether. 

Physically, these results can be read as a competition between the gravity of the black hole and that of the magnetic field's own energy. Near the black hole, light behaves much as in Kerr. Far from it, the Bertotti–Robinson curvature dominates and supports a second, stable set of orbits. A sufficiently strong magnetic field can alter this structure and eliminate the separation between the two regions.

We also classify null geodesics on the observer's sky. In addition to direct-capture trajectories, we identify bounce-capture trajectories, which undergo a radial turning point before reaching the horizon, and radially trapped trajectories, which are bounded on both sides of the observer. Neither of the latter two classes connects the observer to the source surface, and both therefore contribute to the dark region of the observer's sky. Consequently, the critical curve does not, in general, coincide with the boundary of the dark region. Some critical arcs separate two dark or two bright classes, while some edges arise from grazing contact with the source surface, with no spherical orbit involved. The sky fractions depend on where the observer and sources are placed, and should not be read as intrinsic properties of the black hole.

Our analysis is restricted to null geodesics in the electrovacuum spacetimes in the patch $r_+<r$ or $r_x<r$. The spacetime is not asymptotically flat, so the sky maps rely on a finite observer and a chosen source surface, and for horizonless configurations also on an absorbing inner core. The fields required for visible effects, $Bm\sim0.1$, correspond to about $3.6\times10^{8}$ G for the mass of M87* ($6.5\times10^9M_{\odot}$ \cite{EHT2019}), far above the $1$–$30$ G field estimated for the radiating plasma near its horizon \cite{EHT2021Magnetic}. This comparison indicates that the field strengths required for pronounced effects in our model are far above those inferred for M87*, although the two field estimates refer to different physical settings and should not be interpreted as a direct comparison of equivalent field configurations.

Future work could compute photon region morphology, ray fates and black hole shadows for a charged KN-BR spacetime and investigate how the additional charge parameter modifies the photon regions and shadows. Another interesting direction is to study the wave dynamics associated with the stable photon orbits. Stable trapping can support long-lived perturbations and has been associated with possible instabilities in certain ultracompact spacetimes \cite{Cardoso2014,Keir2016,Cunha2017}. It would therefore be worthwhile to investigate whether analogous phenomena occur in Kerr-BR$_0$, and whether the stable photon region has implications for the stability of the spacetime.


\begin{acknowledgments}
I am grateful to Volker Perlick for his insightful discussions and for carefully reviewing the manuscript. I also thank my supervisors, Mikołaj Korzyński and Marius Adrian Oancea, for their valuable discussions and feedback on presentations of this work.

Claude Sonnet 5.6 was used to assist with the development of numerical code and the production of figures. ChatGPT Astra 6.3 was used to provide a detailed review of the manuscript. I take full responsibility for the content of this work, including the numerical results, figures and conclusions.
\end{acknowledgments}

\appendix

\section{Scaling}
\label{app:scaling}
The scaling of different quantities in units $G=c=1$, $m=1$ is given in Table \ref{tab:rescaling}.
\begin{table}[h]
\centering
\begin{tabular}{ll}
\hline
Quantity & Becomes \\
\hline
$r,\ a,\ m,\ e$ & $r/m,\ a/m,\ 1,\ e/m$ \\
$B$ & $Bm$ \\
$L/E$& $(L/mE)$\\
$K/E^2$ & $K/(m^2E^2)$ \\
$t,\ \rho,\ \Delta,\ Q$ & $t/m,\ \rho/m,\ \Delta/m^2,\ Q/m^2$ \\
$\Omega,\ P,\ I,\ k,\ s$ & $\Omega,\ P,\ I,\ k,\ s$\\
$\mu$& $\mu/m$ \\
\hline
\end{tabular}
\caption{Rescaling of the KN-BR quantities by $m$ (units $G=c=1$, $m=1$).}
\label{tab:rescaling}
\end{table}

\label{app:derivations}
\section{Radial confinement}
\label{app:radial_confinement}
The full expression for $\hat {\mathcal R}$ for $K/E^2=(K/E^2)_{\max}$ for $m=1,e=0$(see \ref{sec:radial_confinement}) is 
\begin{equation}
\hat{\mathcal R}=
\begin{aligned}
& \frac{4}{1+B^2}r^3 + \left[a^2-2a\ell-\frac{1+5B^2}{B^2(1+B^2)^2}\right]r^2 \\
+& \frac{2\left[1+a^2B^2(1+B^2)\right]}{B^2(1+B^2)^2}r+ (a^2-a\ell)^2-\frac{a^2}{B^2(1+B^2)}.
\end{aligned}
\end{equation}
\section{Critical spin values}
\label{app:critical_spin_values}
\subsection{$a_x$}
\label{app:a_x}
We look for the value of $a$ for which $ B_{\rm{CTC}}$ and $ B_3$ coincide. We take $a=1/[B(1+B^2)]$ from Eq. \eqref{eq:B_CTC_condition} and plug it in Eq. \eqref{eq:Z}. We take its discriminant with respect to $r$ and look for the root that corresponds to $ B_{\rm{CTC}}=B_3$. We find the polynomial in $a$
\begin{align*}
0=&455119613823287296\,a^{16}-5127055438774272\,a^{14}\\
-&19296651144658944\,a^{12}
+1572524258276608\,a^{10}\\
-&102018177978096\,a^{8}-46776566030208\,a^{6}\\
&+8903102324104\,a^{4}-2823002928\,a^{2}+531441.
\end{align*}
We find $a_x\approx0.41583$ as the root where $ B_{\rm{CTC}}$ and $ B_{3}$ coincide. We also find $a=0.3842$ satisfies the equation. However, it corresponds to $B=1.1361$, and the repeated root is $r\approx0.186<r_+=0.644$. It lies inside the horizon, and hence we ignore it.
\subsection{$a_*$}
\label{app:a_*}
$B_2$ and $B_3$ merge for $a=a_*$ for a repeated root of the polynomial $F(\beta,a)$ with respect to $\beta$. 
\begin{align*}
    \operatorname{Disc}_\beta F(\beta,a_*)=0.
\end{align*}
We calculate this discriminant using the resultant 
\begin{align*}
    \operatorname{Res}_{\beta} \left(F,\frac{\partial F}{\partial\beta}\right)=0,
\end{align*}
which yields the following degree-$22$ polynomial obtained using $\rm{SymPy}$ 
\begin{align*}
0=&1858719744a^{22}-63784433664a^{20}+9391377180096a^{18}\\-&323357192100864a^{16}+4867225821608769a^{14}\\
&-25530218286213024a^{12}+49076806261872096a^{10}\\&-20037759730260480a^8+2285809862144256a^6\\
&-12524762861568a^4+177963008a^2-5308416,
\end{align*}
 and select the root corresponding to the merger of  $B_2$ and $B_3$. The polynomial has positive roots $0.0763$, $0.4409$ and $0.5480$. We discard the first as it corresponds to $B_{\rm ctc}<B$ and the second because it has $r_c = 0.1513 < r+ = 0.9681$. The third root $a_*/m=0.5480$ corresponds to the merger of  $B_2$ and $B_3$ at $Bm = 0.6224$.
 \subsection{$a_s$}
 \label{app:a_s}
Define $\beta=B^2$, $c=1+\beta$, $h=1-a^2c^2$, $x=cr-1$. Then $G=\tfrac{4(1+x)}{c^4}\,J(x)$, with
\begin{equation}
  J=h(1-\beta h)+6\beta h\,x^2+(1+\beta h)^2x^3-3\beta(1-\beta h)x^4-2\beta^2x^6 .
\end{equation}
Since $1+x=cr>0$, a double root of $G$ is a double root of $J$. For $h<0$ and $x>0$, one has
\[
  \big(J/x^3\big)'=-3(1-\beta h+2\beta x^2)\,(\beta x^4+h)/x^4,
\]
so $J/x^3$ has a unique maximum at $x_0=(-h/\beta)^{1/4}$. A double root of $J$ therefore occurs exactly when this maximum vanishes. With $p=\sqrt{-\beta h}$ this is
\begin{equation}
  (1-p)^2=4\sqrt{\beta p}
  \;\Longleftrightarrow\;
  \beta=\frac{(1-p)^4}{16\,p},\qquad
  a=\frac{\sqrt{1+p^2/\beta}}{1+\beta}.
  \label{eq:Bstab_param}
\end{equation}
This gives $B_{\rm stab}(a)$ in parametric form. At $B=B_{\rm CTC}$ one has $ac=1/B$, hence $p^2=1-\beta$. Inserting this into~\eqref{eq:Bstab_param} gives
\begin{equation}
  \beta^3+128\,\beta^2+128\,\beta-256=0,\qquad \beta=B_s^2,
\end{equation}
whose root in $(0,1)$ yields $B_s m=0.998706$ and $a_s/m=1/[B_s(1+B_s^2)]=0.501296$.
 \section{$\mathcal{N}'$}
 \label{app:N_prime}
 In $m=1$ units, we find
 \begin{align}
     \mathcal N'(r,0)=&4\Big[1-a^2B^2(1+B^2)^2\Big]r^3\\\nonumber
+&12a^2B^2(1+B^2)r^2\\\nonumber
+&2a^2\left[1-5B^2-a^2B^2(1+B^2)^2\right]r\\\nonumber
+&2a^2\Big[1+a^2B^2(1+B^2)\Big].
 \end{align}
 $B<B_{\rm{CTC}}$ condition from Eq. \eqref{eq:B_CTC_condition} implies the coefficients of $r^3$, $r^2$ and $r^0$, respectively, $c_3$, $c_2$ and $c_0$, are positive. But the coefficient of $r$,
 \begin{equation}
     c_1 = 2a^2\left[1-5B^2-a^2B^2(1+B^2)^2\right],
 \end{equation}
 is not manifestly positive. We want to establish
\begin{equation}
   \mathcal N'(r,0)>0\qquad \forall r>0
\end{equation}
throughout the physically admissible parameter domain. Because $c_3,c_2>0$, there are two cases:

\textbf{Case A: }$c_1\geq0$\textbf{.}
Then $\mathcal N'(r,0)>0$ for $r>0$. Positivity is therefore established in this case.

\textbf{Case B: }$c_1<0$\textbf{.}
We can show that the quadratic $c_2r^2+c_1r+c_0>0$ for all real $r$ if $B\le2\sqrt{6}$. 
\begin{align*}
    c_1 &= 2a^2\left[1-5B^2-a^2B^2(1+B^2)^2\right]<0,\\
    0&<5B^2 + \left[a^2B^2(1+B^2)^2-1\right].\\
\end{align*}
Recall that for $B<B_{\rm CTC}$, $ \left[a^2B^2(1+B^2)^2-1\right]<0$, therefore,
\begin{align*}
     5B^2+\left[a^2B^2(1+B^2)^2-1\right]<5B^2,\\
     c_1^2<100a^4B^4.
\end{align*}
Similarly
\begin{align*}
    c_2c_0&=24a^4B^2(1+B^2)\left[1+a^2B^2(1+B^2)\right],\\
    4c_2c_0&>96a^4B^2(1+B^2).
\end{align*}
Thus, the discriminant $c_1^2-4c_2c_0<0$ if $B^2<24.$ Thus for $B\le2\sqrt{6}$, the quadratic is positive for all $r>0$. Naked singularities require $B_{\rm ext}<B<B_{\rm CTC}$, forcing $a>m/2$. $a>m/2$ and $aB(1+B^2)<1$ give $B<1$. Hence, $B\le2\sqrt{6}$ is satisfied. Since $c_3r^3>0$, $\mathcal N'>0$ for all $r>0$.

\textbf{Corollary:} $\mathcal N(r,0)$ has $\mathcal N(0)=-a^4B^2<0$, leading coefficient $1-a^2B^2(1+B^2)^2>0$, and is strictly increasing. So it has a unique positive root $r_x$, and $\tilde g_{\varphi\varphi}>0$ for $r>r_x$ at all angles, given the axis value \eqref{eq:N_axis}.

For black-hole spacetimes, positivity can be established directly in the exterior. Introduce the variables of Appendix \ref{app:critical_spin_values},
\[
    \beta=B^2,\qquad c=1+\beta,\qquad
    h=1-a^2c^2,\qquad x=cr-1.
\]
For $r_+<r$, we have $x>h\geq0$, and hence
\[
    Q=\frac{(x^2-h)(1+\beta x^2)}{c^2}
    <r^2(1+\beta c^2r^2).
\]
It follows that
\[
    \mathcal N(r,0)>
    (1-a^2\beta c^2)r^4+a^2r^2+a^4>0,
\]
where the last inequality follows from the causality bound $B<B_{\rm CTC}$, which implies $a^2\beta c^2<1$.
\section{Carter observer critical curves}
\label{app:shadow}
Following the approach of Ref. \cite{Grenzebach2014}, we determine the shadow of a Kerr-BR$_0$ black hole as observed by a Carter observer at $(r_o,\theta_o)$. The observer's orthonormal tetrad is
\begin{align}
e_0 &= \frac{\Omega}{\rho\sqrt Q}
\left[(r^2+a^2)\partial_t+a\partial_\varphi\right],\\
e_1 &= \frac{\Omega\sqrt P}{\rho}\partial_\theta,\\
e_2 &= -\frac{\Omega}{\rho\sqrt P\sin\theta}
\left(a\sin^2\theta\,\partial_t+\partial_\varphi\right),\\
e_3 &= -\frac{\Omega\sqrt Q}{\rho}\partial_r,
\end{align}
where $g(e_\mu,e_\nu)=\eta_{\mu\nu}$, the Minkowski metric.

We assume that light sources are distributed on a sphere $r=r_L>r_o$. A past-directed null ray with tangent
\begin{equation}
\dot\lambda
=\dot r\,\partial_r+\dot\theta\,\partial_\theta
+\dot\varphi\,\partial_\varphi+\dot t\,\partial_t
\end{equation}
can be decomposed in the observer's frame as
\begin{align}
\dot\lambda&=\alpha[
-e_0+\sin\vartheta_C\cos\psi_C\,e_1\\\nonumber
&+\sin\vartheta_C\sin\psi_C\,e_2
+\cos\vartheta_C\,e_3],
\end{align}
where $(\vartheta_C,\psi_C)$ are celestial coordinates on the observer's sky. The normalization factor is
\begin{equation}
\alpha=g(\dot\lambda,e_0)
=\frac{\Omega}{\rho\sqrt Q}
\left[-(r^2+a^2)E+aL\right].
\end{equation}
Comparing the radial and polar components of the two expressions for $\dot\lambda$, and using the separated geodesic equations, gives
\begin{subequations}
    \begin{align}
\sin\vartheta_C
&=\left.
\frac{\sqrt{QK/E^2}}{\Big|r^2+a^2-aL/E\Big|}
\right|_{(r_o,\theta_o)},
\label{eq:Theta_C}\\
\sin\psi_C
&=\left.
\frac{L/E-a\sin^2\theta}
{\sin\theta\sqrt{PK/E^2}}
\right|_{(r_o,\theta_o)}.
\label{eq:psi_C}
\end{align}
\end{subequations}
The signs of the cosines determine the appropriate angular branches:
\begin{align}
\cos\psi_C
&=\sigma_\theta\sqrt{1-\sin^2\psi_C},
&
\sigma_\theta&=\operatorname{sign}(\dot\theta)
                 \operatorname{sign}(\alpha),\\
\cos\vartheta_C
&=\sigma_r\sqrt{1-\sin^2\vartheta_C},
&
\sigma_r&=-\operatorname{sign}(\dot r)
                 \operatorname{sign}(\alpha).
\end{align}
In the limit $B\to0$, these expressions reduce to the standard Kerr celestial coordinates for a finite observer \cite{Grenzebach2014}.

\begin{figure*}[htbp]
    \centering
    \includegraphics[width=0.92\textwidth]{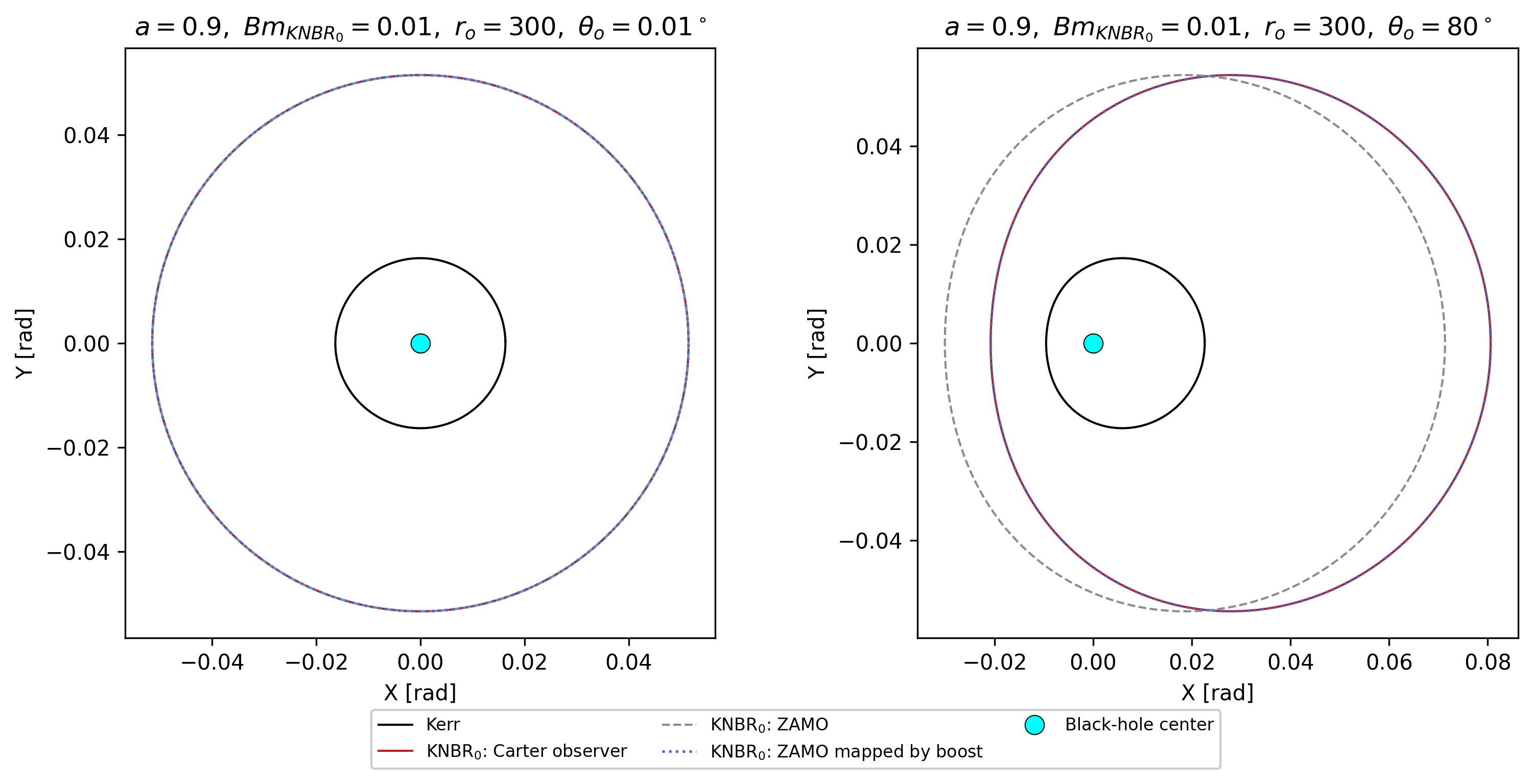}
    \caption{We plot the critical curves for a Kerr (ZAMO) and a Kerr-BR$_0$ (ZAMO and Carter observer) black hole at $r_o/m=300$, with $\theta_o=0.01^\circ,80^\circ$. We also plot the ZAMO curve boosted into Carter frame using Eqs. \eqref{eq:nC_phi}--\eqref{eq:nC_theta}.}
    \label{fig:Critical_curves}
\end{figure*}

The critical rays provide the shadow boundary if they separate visible from dark directions \cite{PerlickTsupko2022}. Their conserved quantities are therefore given by the spherical-orbit expressions in Eqs.~\eqref{eq:Spherical_L} and \eqref{eq:Spherical_K}. The resulting critical curves for $a/m=0.9$, $Bm=0.01$ and an observer at $r_0/m=300$ and $\theta_0=0.01^\circ,80^\circ$ are shown in Fig.~\ref{fig:Critical_curves}. We reproduce the results of Ref. \cite{Wan2026} for the critical curves for Kerr and Kerr-BR$_0$ ZAMO.  Recall from Sec. \ref{sec:edge} that critical curves are not all shadow edges.

The critical curves obtained using a Carter observer can be compared with those obtained for a ZAMO. The two observer frames are related by a local Lorentz boost in the azimuthal direction. The relative velocity is
\begin{equation}
v=\frac{\omega_C-\omega_Z}{N}
\sqrt{\tilde g_{\varphi\varphi}},
\end{equation}
where
\begin{equation}
\omega_C=\frac{a}{r^2+a^2},
\qquad
\omega_Z=-\frac{\tilde g_{t\varphi}}
{\tilde g_{\varphi\varphi}},
\qquad
N^2=-\tilde g_{tt}
+\frac{\tilde g_{t\varphi}^2}{\tilde g_{\varphi\varphi}},
\end{equation}
and $\tilde g_{\mu\nu}=\Omega^2g_{\mu\nu}$. The closed-form boost velocity can thus be obtained as
\begin{equation}
v=\frac{a\sin\theta}{r^2+a^2}\sqrt{\frac{Q}{P}}
    \label{eq:rel_velocity}
\end{equation}

Since the celestial angles $(\vartheta,\psi)$ are conformally invariant, we can use the conformal metric. Thus, the corresponding celestial curves are related by the special-relativistic aberration transformation
\begin{equation}
    u_C = \gamma(u_Z+v e_{(\varphi)Z}),\quad\gamma=\frac{1}{\sqrt{1-v^2}},
\end{equation}
where $e_{(\varphi)Z}$ is the ZAMO's azimuthal unit vector. The photon direction measured in the ZAMO frame transforms to the Carter observer frame as
\begin{align}
    n_C^{(\varphi)} &= \frac{n_Z^{(\varphi)}-v}{1-v n_Z^{(\varphi)}}, \label{eq:nC_phi}\\
    n_C^{(r)} &= \frac{n_Z^{(r)}}{\gamma\bigl(1-v n_Z^{(\varphi)}\bigr)}, \label{eq:nC_r}\\
    n_C^{(\theta)} &= \frac{n_Z^{(\theta)}}{\gamma\bigl(1-v n_Z^{(\varphi)}\bigr)}. \label{eq:nC_theta}
\end{align}
We confirm that the Carter critical curves obtained by boosting a ZAMO using Eqs. \eqref{eq:nC_phi}--\eqref{eq:nC_theta} match with those obtained from Eqs. \eqref{eq:Theta_C} and \eqref{eq:psi_C} numerically to $10^{-14}$. As a check of our implementation, we recover the critical-curve areas of Ref. \cite{Wan2026} for $e=0$, $B m\in\{0,\,0.01\}$ to within 0.05 $m^2$ in Table \ref{tab:wan_comparison}.
\begin{equation}
    A_{\rm sh}=2\left|\int_{s_1}^{s_2}Y\,\frac{dX}{dr}\,dr\right|,
    \label{eq:area}
\end{equation}
where $X=-r_o\frac{n^{(\phi)}}{n^{(r)}}, Y=r_o\frac{n^{(\theta)}}{n^{(r)}}$ and $s_1,s_2$ are the two accessible unstable roots of $\Theta(\theta_o;r)=0$.
\begin{table}[t]
    \centering
    \begin{tabular}{c c c c}
    \hline
    $Bm$ & $\theta_o$ & Table 2 of Ref. \cite{Wan2026}& $\text{This work}$\\
    \hline
    $0$    & $0.01^\circ$ & $75.4$  & $75.4383$\\
    $0$    & $17^\circ$   & $75.7$  & $75.6980$\\
    $0$    & $80^\circ$   & $79.0$  & $78.9586$\\
    $0.01$ & $0.01^\circ$ & $751.4$ & $751.4382$\\
    $0.01$ & $17^\circ$   & $754.1$ & $754.0961$\\
    $0.01$ & $80^\circ$   & $787.3$ & $787.2715$\\
    \hline
    \end{tabular}
    \caption{Critical curve area from Eq. \eqref{eq:area} comparison of values from Table 2 of Ref. \cite{Wan2026} for $a/m=0.9$ and $r_o/m=300$.}
    \label{tab:wan_comparison}
\end{table}
\bibliography{references}
\end{document}